\documentclass[a4paper,11pt]{article}
\pdfoutput=1
\usepackage{jheppub}
\makeatletter\gdef\@fpheader{}\makeatother 
\usepackage[T1]{fontenc}
\usepackage[utf8]{inputenc}
\usepackage{graphicx}
\usepackage{amsmath,amssymb,amsfonts}
\usepackage{slashed}
\title{Analytical quasiparticle solutions to the fermionic Kadanoff--Baym equations at finite density}

\author{Amelie Claussen}
\author{and Sebasti\'an Mendizabal}

\affiliation{Department of Physics, Universidad T\'ecnica Federico Santa Mar\'ia,\\ Valpara\'iso, Chile}

\emailAdd{amelie.claussen@usm.cl}
\emailAdd{sebastian.mendizabal@usm.cl}

\abstract{We derive analytical real-time spectral and statistical propagators for a Dirac fermion coupled to an equilibrium reservoir at finite temperature and chemical potential. The chemical potential, conjugate to the total charge of the fermion and the reservoir, is introduced as a common phase of all charged fields, generated by the grand-canonical time evolution; equivalently, it acts as a constant temporal background field. We solve the Kadanoff--Baym equations on the Schwinger--Keldysh contour in the quasiparticle and narrow-width approximations, resumming the shifts of the pole positions and widths while keeping the amplitudes at leading order. The solution resolves fermion and antifermion branches with distinct energies and damping rates, and separates the reservoir-driven contribution, which recovers the KMS relation at late times, from the homogeneous contribution that carries the memory of the initial state. This phase does not affect the relative evolution of the two branches. The physical effects of the chemical potential arise from the thermal weights of the two branches, whose asymmetry appears in the \(\gamma^0\) component of the equal-time statistical propagator, and from the dependence of the reservoir self-energy on \(\mu\), which shifts and splits the two branches. In a charge-conserving Yukawa model, the Pauli blocking of the reservoir splits the fermion and antifermion widths by tens of percent at \(\mu\sim T\); as a consequence, a charge-neutral perturbation of the fermion produces a transient excess charge of the fermionic subsystem relative to equilibrium, compensated by the reservoir, as also follows in the kinetic limit. A frequency-resolved numerical evaluation confirms the analytical solution to the expected accuracy.}


\begin{document}
\maketitle
\flushbottom

\section{Introduction}
\label{Intro}
The real-time dynamics of fermionic quantum fields at finite temperature and nonzero chemical potential is relevant in several areas of high-energy physics, including baryon-rich matter, dense astrophysical environments, and cosmological systems with conserved charge asymmetries~\cite{kolb,Weinberg:2008zzc,lebellac}. In these settings, equilibration rates, damping scales, transport coefficients, and in-medium propagators are intrinsically real-time quantities. At finite density, the fermion and antifermion excitations carry different effective branch energies. The chemical potential shifts these energies in opposite directions and changes the statistical weights entering two-time correlation functions.

Concrete applications include hot and dense QCD matter produced in heavy-ion collisions, where beam-energy scan programs explore the QCD phase diagram at finite baryon chemical potential and where quark damping, thermalization, and transport are real-time observables~\cite{Bzdak:2019pkr,Pisarski1992,CaronHuot:2007gq}. Closely related finite-density fermionic dynamics also appears in dense quark matter and compact-star interiors, including possible color-superconducting phases and neutron-star matter~\cite{Alford:2007xm,Lattimer:2021}. In core-collapse supernovae and neutron-star mergers, baryon and lepton chemical potentials enter neutrino opacities and equilibration rates in hot and dense matter~\cite{Roberts:2016mwj,Mirizzi:2015eza}. Similar closed-time-path and Kadanoff--Baym methods are used in quantum treatments of leptogenesis and electroweak baryogenesis, where memory effects, damping, and CP-asymmetric fermionic media play a central role~\cite{Anisimov:2010aq,Prokopec:2003pj,Erdas:1993uc,Berges:2004yj}. Applications to chiral or parity-violating media require extending the Dirac structure of the self-energy used below.

In equilibrium, a chemical potential is commonly represented through shifted frequencies, shifted self-energy arguments, and modified Fermi--Dirac occupation factors~\cite{Weldon:2007zz,Loewe:2004zw,Loewe:2005df,Mallik:2009pj,Sasagawa:2011gn,Sasagawa:2011nh}. Although this representation is compact in frequency space, it does not by itself expose how the two finite-density branches propagate, relax, and lose preparation-dependent memory in real time. A nonequilibrium statistical propagator contains an inhomogeneous contribution fixed by the thermal reservoir and a homogeneous contribution transporting the initial correlations~\cite{Anisimov:2008dz,Mendizabal:2016zkk}. Obtaining both contributions in an explicit two-time, branch-resolved form is the analytical problem addressed here.

The Schwinger--Keldysh formalism and the Kadanoff--Baym equations provide a direct framework for this problem~\cite{Schwinger:1960qe,Keldysh:1964ud,Bakshi:1962dv,Bakshi:1963bn,kadanoff,Drewes:2012qw}. Spectral and statistical propagators evolve on a closed time contour and remain matrices in spinor space. The spectral propagator determines the quasiparticle poles, widths, and Dirac residues, whereas the statistical propagator carries the branch occupations and initial correlations. A nonzero chemical potential, conjugate to the total charge carried by the fermion and the reservoir, may be introduced as a constant temporal background gauge field acting on all charged fields, shifting the time derivative and reorganizing the real-time evolution into fermion and antifermion branches.

Our principal result is an analytical leading-order quasiparticle solution of the fermionic Kadanoff--Baym equations at finite density. We first derive the branch-resolved spectral propagator, retaining the distinct fermion and antifermion branch energies, damping rates, and spinor residues. We then solve the inhomogeneous statistical equation and combine it with the homogeneous solution that transports spin-unpolarized branch-diagonal occupation shifts and optional fermion--antifermion correlations. The result makes explicit which part of the two-time propagator is fixed by the equilibrium reservoir and which part retains information about the initial preparation. It also separates the different ways in which the chemical potential enters: a common phase from the shifted time evolution, which does not affect the relative phase of the two branches; the finite-density thermal weights, whose asymmetry appears in the equal-time statistical propagator; and the dependence of the reservoir self-energy on \(\mu\), which shifts and splits the two branches.

The calculation uses a stationary equilibrium reservoir, time-translation-invariant self-energies, and the quasiparticle and narrow-width approximations. Backreaction and center-time-dependent self-energies, which can modify the spectral propagator away from the stationary limit, are not included~\cite{Mendizabal:2016zkk}. Unlike the scalar case~\cite{Haber:1981fg,Haber:1981ts,Bernstein:1990kf,Benson:1991nj,Gusynin:2004xr,Mendizabal:2025abc}, the fermionic problem has no Bose--Einstein condensation threshold; its finite-density structure is instead encoded in the spinor residues, the Fermi--Dirac weights, and the splitting of the two quasiparticle branches.

The paper is organized as follows. In section~\ref{Sec1} we define the open-system setup, the equilibrium reservoir, and the finite-density Kadanoff--Baym equations. In section~\ref{sec:spectral} we solve the spectral equation in the quasiparticle approximation. In section~\ref{sec:statistical} we construct the statistical propagator and separate its homogeneous and inhomogeneous contributions. In section~\ref{sec:example} we illustrate them in a charge-conserving Yukawa model. We conclude in section~\ref{sec:conclusions}. Technical conventions, the pole calculation, the parametrization of the homogeneous initial data, the one-loop self-energy of the model, and a numerical test of the analytical solution are given in appendices~\ref{app:conventions}--\ref{app:accuracy}.

\section{Open-system setup and equilibrium reservoir}
\label{Sec1}
We consider a fermionic field $\Psi$ coupled to a macroscopic thermal reservoir. The reservoir is maintained in grand-canonical equilibrium and is described by the density matrix
\begin{equation}
    \hat\rho_{\rm B}=\frac{1}{Z_{\rm B}}
    \exp[-\beta(\hat H_{\rm B}-\mu\hat{\mathcal Q}_{\rm B})],
    \label{bathdensitymatrix}
\end{equation}
where $\hat H_{\rm B}$ and $\hat{\mathcal Q}_{\rm B}$ are the reservoir Hamiltonian and conserved charge. Equation~(\ref{bathdensitymatrix}) fixes the equilibrium correlators that enter the fermion self-energy. The initial fermionic two-point function need not coincide with its equilibrium value; departures from the reservoir state are encoded independently in the initial statistical correlator. We assume a factorized initial state, \(\hat\rho(t_i)=\hat\rho_\Psi\otimes\hat\rho_{\rm B}\), without initial system--reservoir correlations. Correlated initial states, such as the interacting equilibrium state, generate additional contributions to the Kadanoff--Baym equations that are not considered here~\cite{Garny:2009ni}. We assume that the reservoir remains stationary, so that its self-energies are time-translation invariant, and we neglect the backreaction of the fermionic excitation on the reservoir. To describe the subsequent real-time evolution, we use the Schwinger--Keldysh formalism \cite{Schwinger:1960qe,Keldysh:1964ud}, with a closed time contour $\mathcal C$ that starts at the initial time $t_i$, runs along the real axis to $t_f\to\infty$ and back.
Expectation values in the fermionic Green functions refer to the chosen initial
state of the full system, whereas reservoir contractions entering the
self-energies are evaluated with \(\hat\rho_{\rm B}\).

\subsection{Real-time equations}

For a fermion field $\Psi(x)$ in the $\mathcal{C}$-contour we can define the Green function:
\begin{equation}\label{deltadefinition}
    G_C(x_1,x_2)=\theta_C(x^0_1-x^0_2)G^>(x_1,x_2)+\theta_C(x^0_2-x^0_1)G^<(x_1,x_2)\ ,
\end{equation}
 where 
 \begin{align}
      G^>_{\alpha\beta}(x_1,x_2)&\equiv\langle\Psi_\alpha(x_1)\bar{\Psi}_\beta(x_2)\rangle , \\
      G^<_{\alpha\beta}(x_1,x_2)&\equiv-\langle\bar{\Psi}_\beta(x_2)\Psi_\alpha(x_1)\rangle .
 \end{align}
The dynamics given by the Schwinger--Dyson equation on the contour is
 \begin{equation}\label{schwingerdysoneq}
     (i\slashed{\partial}_1-M)G_C(x_1,x_2)-i\int_Cd^4x'\Sigma_C(x_1,x')G_C(x',x_2)=i\delta_C(x_1-x_2),
 \end{equation}
 where $\theta_C$ is the step function along the contour, $\Sigma_C$ is defined in the same way as in Eq.~(\ref{deltadefinition}) and $\slashed{\partial}_1$ refers to the derivative with respect to $x_1$. One can also define the symmetric and antisymmetric correlators for the Green functions and self-energies; these are called the spectral and the statistical correlators, respectively:
 \begin{align}
         \mathcal O^{\rho}(x_1,x_2)&\equiv i\big( \mathcal O^>(x_1,x_2)-\mathcal O^<(x_1,x_2)\big),\label{plusminusdefinitiosa}\\
     \mathcal O^{F}(x_1,x_2)&\equiv \frac{1}{2}\big( \mathcal O^>(x_1,x_2)+\mathcal O^<(x_1,x_2)\big).\label{plusminusdefinitiosb}
 \end{align}
Note that by construction these functions satisfy the following symmetry properties:
\begin{align}
    \gamma^0[G^{\rho}(x_1,x_2)]^{\dagger}\gamma^0&=-G^{\rho}(x_2,x_1),\\
      \gamma^0[G^{F}(x_1,x_2)]^{\dagger}\gamma^0&=G^{F}(x_2,x_1).\label{gminus}
\end{align}
With the above definitions, Eqs.~(\ref{plusminusdefinitiosa}) and (\ref{plusminusdefinitiosb}), the Schwinger--Dyson equation, Eq.~(\ref{schwingerdysoneq}), in a spatially translation-invariant system $\mathcal{O}(x_1,x_2)=\mathcal{O}(t_1,t_2;\vec{x}_1-\vec{x}_2)$ can be written in momentum space as two coupled differential equations:
\begin{align}
    \big(i\gamma^0\frac{\partial}{\partial t_1} -\vec k\cdot\vec\gamma-M\big)G_{\bf k}^{\rho}(t_1,t_2)
    &+\int_{t_1}^{t_2}dt'\Sigma_{\bf k}^{\rho}(t_1,t')G_{\bf k}^{\rho}(t',t_2)=0,\\
    \big(i\gamma^0\frac{\partial}{\partial t_1} -\vec k\cdot\vec\gamma-M\big)G_{\bf k}^{F}(t_1,t_2)
    &-\int_{t_i}^{t_1}dt'\Sigma_{\bf k}^{\rho}(t_1,t')G_{\bf k}^{F}(t',t_2)\nonumber\\
    &+\int_{t_i}^{t_2}dt'\Sigma_{\bf k}^{F}(t_1,t')G_{\bf k}^{\rho}(t',t_2)=0.
\end{align}
Because the reservoir is in thermal equilibrium, its self-energies are time-translation invariant and depend only on the time difference, \(\Sigma_{\bf k}^{\rho,F}(t_1,t_2)=\Sigma_{\bf k}^{\rho,F}(t_1-t_2)\). Consequently, the spectral propagator also depends only on \(t_1-t_2\), \(G_{\bf k}^{\rho}(t_1,t_2)=G_{\bf k}^{\rho}(t_1-t_2)\) \cite{Anisimov:2008dz}. The Kadanoff--Baym equations then read
\begin{align}
    \big(i\gamma^0\frac{\partial}{\partial t_1} -\vec k\cdot\vec\gamma-M\big)G^{\rho}_{\bf k}(t_1-t_2)
    &=\int_{t_2}^{t_1}dt'\Sigma^{\rho}_{\bf k}(t_1-t')G_{\bf k}^{\rho}(t'-t_2),\label{KBequations}\\
    \big(i\gamma^0\frac{\partial}{\partial t_1} -\vec k\cdot\vec\gamma-M\big)G^{F}_{\bf k}(t_1,t_2)
    &=\int_{t_i}^{t_1}dt'\Sigma^{\rho}_{\bf k}(t_1-t')G^{F}_{\bf k}(t',t_2)\nonumber \\
    &\quad-\int_{t_i}^{t_2}dt'\Sigma^{F}_{\bf k}(t_1-t')G^{\rho}_{\bf k}(t'-t_2).\label{firstKBequationzeromu}
\end{align}

Notice that in thermal equilibrium the Kubo--Martin--Schwinger (KMS) relation that relates the statistical and spectral propagators in $\omega$-space is~\cite{10.1143/PTP.14.351,Kubo:1957mj,Martin:1959jp}:
 \begin{equation}\label{kmsmasymenos}
     G^{F}_{\bf k}(\omega)=-\frac{i}{2}\tanh{\Big(\frac{\beta \omega}{2}\Big)}G^{\rho}_{\bf k}(\omega).
 \end{equation}

 The introduction of a chemical potential is associated with a conserved charge generated by a symmetry of the system. Since the interaction exchanges charge between the fermion and the reservoir, the conserved quantity is the total charge $\hat{\mathcal Q}=\hat{\mathcal Q}_\Psi+\hat{\mathcal Q}_{\rm B}$, which receives contributions from the fermion field and from the charged constituents of the thermal reservoir. The chemical potential is therefore conjugate to this total charge and is common to all particles that carry it: a species with charge $q_j$ (in units of the fermion charge) is weighted by $q_j\mu$, so that fermions and antifermions carry $\pm\mu$. In the grand-canonical ensemble, the time evolution is generated by \(\hat K=\hat H-\mu\hat{\mathcal Q}\). Since \([\hat H,\hat{\mathcal Q}]=0\), \(e^{i\hat Kt}=e^{i\hat Ht}e^{-i\mu\hat{\mathcal Q}t}\), and since the fermion field lowers the charge by one unit, \([\hat{\mathcal Q},\Psi]=-\Psi\), the Heisenberg fields generated by \(\hat K\) and by \(\hat H\) differ only by a phase,
\begin{equation}\label{fieldphase}
    \Psi_K(t)\equiv e^{i\hat Kt}\,\Psi\,e^{-i\hat Kt}=e^{i\mu t}\,\Psi_H(t),\qquad
    \bar\Psi_K(t)=e^{-i\mu t}\,\bar\Psi_H(t).
\end{equation}
The same phase is acquired by every field that carries the charge, in particular by the charged constituents of the reservoir, while neutral fields are unaffected. The chemical potential therefore enters the time evolution as a common phase of all charged fields. For the two-point functions, Eq.~(\ref{fieldphase}) gives \(G_{{\bf k},\mu}(t_1,t_2)=e^{i\mu(t_1-t_2)}G_{\bf k}(t_1,t_2)\), where \(G_{{\bf k},\mu}\) is built from \(\Psi_K\) and \(G_{\bf k}\) from \(\Psi_H\). The fermion self-energy is the correlator of the operator \(\partial\mathcal L_{\rm int}/\partial\bar\Psi\), which carries the same charge as \(\Psi\) because the interaction conserves the total charge. It therefore acquires the same phase,
\begin{equation}\label{sigmamu}
    \Sigma^{\rho,F}_{{\bf k},\mu}(t_1-t_2)=e^{i\mu(t_1-t_2)}\,\Sigma^{\rho,F}_{\bf k}(t_1-t_2).
\end{equation}

Equivalently, inserting Eq.~(\ref{fieldphase}) into the equation of motion of \(\Psi_H\) turns the time derivative into \(\partial_t-i\mu\). Following Refs.~\cite{Weldon:2007zz,Loewe:2005df}, the chemical potential can thus be treated as an external constant temporal gauge field, \(\partial_{\nu}\rightarrow\partial_{\nu}+iA_{\nu}\) with \(A_{\nu}=-\mu\delta_{\nu0}\), which acts on all charged fields, including those of the reservoir that enter the fermion self-energy. In frequency space, the phase in Eq.~(\ref{sigmamu}) corresponds to a shift of the argument, $\Sigma^{\rho,F}_{{\bf k},\mu}(\omega)=\Sigma^{\rho,F}_{\bf k}(\omega+\mu)$. Here $\Sigma^{\rho,F}_{\bf k}$ denotes the self-energy defined with the time evolution generated by $\hat H$ (see also appendix~\ref{app:conventions}), whereas $G_{{\bf k},\mu}$ and $\Sigma_{{\bf k},\mu}$ refer to the evolution generated by $\hat K$. In addition to this kinematic phase, $\Sigma^{\rho,F}_{\bf k}$ depends on $\mu$ through the grand-canonical state, Eq.~(\ref{bathdensitymatrix}), of the reservoir. Accordingly, the KMS relation, Eq.~(\ref{kmsmasymenos}), holds with $\tanh(\beta\omega/2)$ for the quantities defined with $\hat K$, whose generator coincides with that of the density matrix, and with $\tanh[\beta(\omega-\mu)/2]$ for those defined with $\hat H$, e.g.\ $\Sigma^{F}_{\bf k}(\omega)=-\frac{i}{2}\tanh[\beta(\omega-\mu)/2]\,\Sigma^{\rho}_{\bf k}(\omega)$.

The Kadanoff--Baym equations (\ref{KBequations}) and (\ref{firstKBequationzeromu}) hold for the quantities defined with \(\hat H\), since their derivation only uses the Heisenberg evolution and is independent of the state. Inserting \(G_{\bf k}=e^{-i\mu(t_1-t_2)}G_{{\bf k},\mu}\) and Eq.~(\ref{sigmamu}), the phases in each memory integral combine into the common factor \(e^{-i\mu(t_1-t_2)}\), while the derivative acting on the phase produces the shift \(\partial_{t_1}\to\partial_{t_1}-i\mu\). The Kadanoff--Baym equations for the quantities defined with \(\hat K\) therefore read
 \begin{align}
    \big(i\gamma^0(\partial_{t_1}-i\mu) -\vec k\cdot\vec\gamma-M\big)G^{\rho}_{{\bf k},\mu}(t_1-t_2)
    &=\int_{t_2}^{t_1}dt'\Sigma^{\rho}_{{\bf k},\mu}(t_1-t')G_{{\bf k},\mu}^{\rho}(t'-t_2),\label{KBequationsmu}\\
    \big(i\gamma^0(\partial_{t_1}-i\mu)-\vec k\cdot\vec\gamma-M\big)G^{F}_{{\bf k},\mu}(t_1,t_2)
    &=\int_{t_i}^{t_1}dt'\Sigma^{\rho}_{{\bf k},\mu}(t_1-t')G^{F}_{{\bf k},\mu}(t',t_2)\nonumber \\
    &\quad-\int_{t_i}^{t_2}dt'\Sigma^{F}_{{\bf k},\mu}(t_1-t')G^{\rho}_{{\bf k},\mu}(t'-t_2).\label{firstKBequationmu}
\end{align}

The solutions derived below rely on the following assumptions, which define their regime of validity. (i) The reservoir is rotationally invariant and parity conserving in its rest frame, with four-velocity \(u^\mu\), so that the fermion self-energy admits the decomposition into \(\slashed k\), \(\slashed u\) and the unit matrix used in section~\ref{sec:spectral}; structures involving \(\gamma^5\), as in chiral or parity-violating media, are not included. (ii) The spectral function is dominated by one fermion and one antifermion quasiparticle pole. At high temperature, the fermion propagator develops additional collective branches, the plasminos, with a residue that is exponentially suppressed for hard momenta~\cite{Weldon:1999th}; our results therefore apply to hard momenta, \(|\vec k|\gg m_\infty\), where the medium scale \(m_\infty\sim g\sqrt{T^2+\mu^2/\pi^2}\) includes the contribution of the charge density, and \(g\) denotes the coupling to the reservoir. (iii) The widths are small compared with the quasiparticle energies, \(\Gamma^\pm_{\bf k}\ll E^+_{\bf k}+E^-_{\bf k}\). (iv) Evaluating the statistical self-energy at the pole also requires its thermal factor to vary slowly across the width, \(\Gamma^\pm_{\bf k}\ll T\). Near the Fermi surface, \(E^-_{\bf k}\simeq0\), this condition becomes restrictive, and the low-temperature limit is not covered by the present approximation. (v) The initial state is factorized, as stated above.
     \section{Spectral propagator at finite density}
\label{sec:spectral}
Setting $y=t_1-t_2$, the first finite-density Kadanoff--Baym equation is
 \begin{equation}\label{KB1}
      \big(i\gamma^0(\partial_{y}-i\mu) -\vec k\cdot\vec\gamma-M\big)G^{\rho}_{{\bf k},\mu}(y)-\int_{0}^{y}dy'\Sigma^{\rho}_{{\bf k},\mu}(y-y')G^{\rho}_{{\bf k},\mu}(y')=0.
 \end{equation}
The initial condition follows from the equal-time anticommutator of the fermion field, and is independent of the chemical potential, namely:
\begin{equation}
     G_{{\bf k},\mu}^{\rho}(y)\big|_{y=0}=i\gamma^0.
 \end{equation}
 The solution to Eq.~(\ref{KB1}) can then be obtained by performing a Laplace transform with respect to the variable $y$:
 \begin{equation}
     G_{{\bf k},\mu}^{\rho}(y)=\int_{C_B}\frac{ds}{2\pi i}\frac{e^{sy}}{-i\gamma^0(s-i\mu)+\vec k\cdot\vec\gamma+M+\widetilde{\Sigma}_{{\bf k},\mu}^{\rho}(s)},
 \end{equation}
where, from Eq.~(\ref{sigmamu}), the Laplace transform of the self-energy is
 \begin{equation}
     \widetilde{\Sigma}_{{\bf k},\mu}^{\rho}(s)=\int_0^{\infty}dy\,e^{-sy}e^{i\mu y}\Sigma^{\rho}_{\bf k}(y)=\widetilde{\Sigma}_{\bf k}^{\rho}(s-i\mu).
 \end{equation}
Here, \( C_B \) denotes the Bromwich contour used in the inverse Laplace transformation. The solution can be obtained by deforming the contour with $s=-i\omega\pm\epsilon$. The retarded and advanced self-energies are then related to the Laplace transform by
\[
\Sigma_{\bf k}^R(\omega) = \widetilde{\Sigma}_{\bf k}^{\rho}(- i\omega + \epsilon), \qquad \Sigma_{\bf k}^A(\omega) = \widetilde{\Sigma}_{\bf k}^{\rho}(- i\omega - \epsilon). 
\]
This gives
 \begin{align}
     G_{{\bf k},\mu}^{\rho}(y)=-\int_{-\infty}^{\infty}\frac{d\omega}{2\pi}e^{-i\omega y}&\Bigg[\frac{1}{\gamma^0(\omega+\mu)-\vec k\cdot\vec\gamma-M-\Sigma_{\bf k}^R(\omega+\mu)}\nonumber\\
     &-\frac{1}{\gamma^0(\omega+\mu)-\vec k\cdot\vec\gamma-M-\Sigma_{\bf k}^A(\omega+\mu)}\Bigg].
 \end{align}
 Performing the change $\omega\rightarrow\omega-\mu$ we obtain:
  \begin{equation}\label{gmenosmuslash}
     G_{{\bf k},\mu}^{\rho}(y)=-\int_{-\infty}^{\infty}\frac{d\omega}{2\pi}e^{-i(\omega-\mu) y}\Bigg[\frac{1}{\slashed k-M-\Sigma_{\bf k}^R(\omega)}
     -\frac{1}{\slashed k-M-\Sigma_{\bf k}^A(\omega)}\Bigg],
 \end{equation}
 where $\slashed k\equiv\gamma^0\omega-\vec k\cdot\vec\gamma$ is evaluated at the shifted frequency $\omega$.
 The self-energy $\Sigma_{\bf k}^R(\omega)$ can be decomposed into its Lorentz structure:
 \begin{equation}
     \Sigma_{\bf k}^R(\omega)=a_{\bf k}(\omega)\slashed k+b_{\bf k}(\omega)\slashed u+c_{\bf k}(\omega),
 \end{equation}
where $\slashed u=\gamma^{\nu}\delta_{\nu 0}$, and $\Sigma_{\bf k}^R(\omega)=[\Sigma_{\bf k}^A(\omega)]^*$. Note that the complex conjugate does not apply to the gamma matrices. The inverse in the first term of Eq.~(\ref{gmenosmuslash}) can be written as
\begin{align}
    [(1-a_{\bf k})\slashed k-b_{\bf k}\slashed u-(1+\frac{c_{\bf k}}{M})M]^{-1}=\frac{(1-a_{\bf k})\slashed k-b_{\bf k}\slashed u+(1+\frac{c_{\bf k}}{M})M}{[(1-a_{\bf k})\slashed k-b_{\bf k}\slashed u]^2-(1+\frac{c_{\bf k}}{M})^2M^2}.
\end{align}
Keeping terms up to first order in the coefficients $a_{\bf k}$, $b_{\bf k}$ and $c_{\bf k}$, the denominator becomes
\begin{align}
    D&=[(1-a_{\bf k})\slashed k-b_{\bf k}\slashed u]^2-(1+\frac{c_{\bf k}}{M})^2M^2,\nonumber\\
    &\approx(1-2a_{\bf k})k^2-2b_{\bf k}\omega-(1+2\frac{c_{\bf k}}{M})M^2,\nonumber\\
    &\approx\omega^2-{\Omega_{\bf k}}(\omega)^2+i\omega\Gamma_{\bf k}(\omega).
\end{align}
where $k^2=\omega^2-\vec{k}^2$. We define the quasiparticle dispersion and width by
\begin{align}
    \Omega_{\bf k}(\omega)^2&\equiv\vec k^2+M^2
+\text{Re}[2a_{\bf k}(\omega^2-\vec k^2)+2b_{\bf k}\omega+2c_{\bf k}M],\\
\Gamma_{\bf k}(\omega)&\equiv-2\text{Im}\Bigg[\frac{a_{\bf k}(\omega^2-\vec k^2)+c_{\bf k}M}{\omega}+b_{\bf k}\Bigg].
\end{align}
The spectral propagator can then be written as
\begin{align}
    G_{{\bf k},\mu}^{\rho}(y)=-\int_{-\infty}^{\infty}\frac{d\omega}{2\pi} e^{-i(\omega-\mu)y}2i\text{Im}\Bigg[\frac{(1-a_{\bf k})\slashed k-b_{\bf k}\slashed u+(1+\frac{c_{\bf k}}{M})M}{DD^*}D^*\Bigg].
\end{align}
To leading order in the self-energy coefficients, the Dirac numerator can be replaced by $\slashed k+M$, and one obtains the Breit--Wigner form
\begin{equation}\label{spectralbreitwigner}
G_{{\bf k},\mu}^{\rho}(y)= i \int_{-\infty}^{\infty} \frac{d\omega}{2\pi} \, e^{-i(\omega-\mu) y} \, \frac{2\, \omega\Gamma_{\bf k}(\omega)}{\left[\omega^2 - \Omega_{\bf k}(\omega)^2\right]^2 + \omega^2\Gamma_{\bf k}(\omega)^2}(\slashed{k}+M).
\end{equation}
After the shift, the chemical potential appears explicitly only in the Fourier kernel \(e^{-i(\omega-\mu)y}\); any further dependence on \(\mu\) enters through the grand-canonical state of the reservoir, Eq.~(\ref{bathdensitymatrix}), which determines \(\Sigma^R_{\bf k}(\omega)\). In the narrow-width approximation the poles of the integrand are determined by the zeros of the real part of the denominator, \(\omega^2-\Omega_{\bf k}(\omega)^2=0\). Since \(\Omega_{\bf k}(\omega)\) itself depends on \(\omega\) through the self-energy coefficients, this is a self-consistent condition, \(\omega=\pm\Omega_{\bf k}(\omega)\), with one positive and one negative solution. We denote them by \(\omega=\Omega^-_{\bf k}\) (fermion) and \(\omega=-\Omega^+_{\bf k}\) (antifermion), with \(\Omega^\pm_{\bf k}>0\), so that the on-shell branch frequencies are defined by
\begin{equation}\label{branchdef}
    \Omega^{-}_{\bf k}=\Omega_{\bf k}\big(\omega=\Omega^{-}_{\bf k}\big),\qquad
    \Omega^{+}_{\bf k}=\Omega_{\bf k}\big(\omega=-\Omega^{+}_{\bf k}\big).
\end{equation}
Explicitly, \(\Omega^-_{\bf k}\) follows from inserting \(\omega=\Omega^-_{\bf k}\) in the definition of \(\Omega_{\bf k}(\omega)^2\), whereas \(\Omega^+_{\bf k}\) follows from inserting \(\omega=-\Omega^+_{\bf k}\). The explicit factor \(\omega\) in the term \(2b_{\bf k}\omega\) therefore changes sign between the two branches, and the coefficients \(a_{\bf k}\), \(b_{\bf k}\), \(c_{\bf k}\) are evaluated at different frequencies:
\begin{align}\label{branchdefexplicit}
    (\Omega^{-}_{\bf k})^2&=\vec k^2+M^2+\text{Re}\Big[2a_{\bf k}(\Omega^{-}_{\bf k})\big((\Omega^{-}_{\bf k})^2-\vec k^2\big)+2b_{\bf k}(\Omega^{-}_{\bf k})\,\Omega^{-}_{\bf k}+2c_{\bf k}(\Omega^{-}_{\bf k})M\Big],\nonumber\\
    (\Omega^{+}_{\bf k})^2&=\vec k^2+M^2+\text{Re}\Big[2a_{\bf k}(-\Omega^{+}_{\bf k})\big((\Omega^{+}_{\bf k})^2-\vec k^2\big)-2b_{\bf k}(-\Omega^{+}_{\bf k})\,\Omega^{+}_{\bf k}+2c_{\bf k}(-\Omega^{+}_{\bf k})M\Big].
\end{align}
This is the origin of the difference between the two branches: \(\Omega^+_{\bf k}=\Omega^-_{\bf k}\) only if \(\Omega_{\bf k}(\omega)\) is even in \(\omega\). Since the coefficients depend on frequency, this requires \({\rm Re}\,a_{\bf k}\) and \({\rm Re}\,c_{\bf k}\) to be even and \({\rm Re}\,b_{\bf k}\) to be odd in \(\omega\), so that \(\omega\,{\rm Re}\,b_{\bf k}\) is even; according to Eq.~(\ref{Csymcoeff}), this is the case at \(\mu=0\).
The corresponding widths are
\begin{align}\label{branchwidths}
    \Gamma^{-}_{\bf k}&\equiv\Gamma_{\bf k}(\Omega^{-}_{\bf k})=-2\,\text{Im}\Bigg[\frac{a_{\bf k}(\Omega^{-}_{\bf k})\big((\Omega^{-}_{\bf k})^2-\vec k^2\big)+c_{\bf k}(\Omega^{-}_{\bf k})M}{\Omega^{-}_{\bf k}}+b_{\bf k}(\Omega^{-}_{\bf k})\Bigg],\nonumber\\
    \Gamma^{+}_{\bf k}&\equiv\Gamma_{\bf k}(-\Omega^{+}_{\bf k})=2\,\text{Im}\Bigg[\frac{a_{\bf k}(-\Omega^{+}_{\bf k})\big((\Omega^{+}_{\bf k})^2-\vec k^2\big)+c_{\bf k}(-\Omega^{+}_{\bf k})M}{\Omega^{+}_{\bf k}}-b_{\bf k}(-\Omega^{+}_{\bf k})\Bigg].
\end{align}
With these definitions both poles lie in the lower half-plane, at \(\omega\simeq\Omega^-_{\bf k}-i\Gamma^-_{\bf k}/2\) and \(\omega\simeq-\Omega^+_{\bf k}-i\Gamma^+_{\bf k}/2\), so that \(\Gamma^\pm_{\bf k}>0\) are the damping rates of the two branches. To leading order in the coupling, the self-energy coefficients may be evaluated at the free on-shell points \(\omega=\pm E_{\bf k}\), with \(E_{\bf k}\equiv\sqrt{\vec k^2+M^2}\).
Evaluating the Fourier kernel at the two poles, it is useful to define the effective branch energies
\[
    E^+_{\bf k}=\Omega_{\bf k}^{+}+\mu,
    \qquad
    E^-_{\bf k}=\Omega_{\bf k}^{-}-\mu .
\]
Here \(E^+_{\bf k}\) is associated with the antifermion pole and \(E^-_{\bf k}\) with the
fermion pole.
The narrow-width pole decomposition, including the retarded--advanced discontinuity and the evaluation of the Dirac residues, is given in appendix~\ref{app:poles}. The shifted Fourier kernel assigns the phase \(\omega-\mu=-E^+_{\bf k}\) to the negative-frequency pole and \(\omega-\mu=E^-_{\bf k}\) to the positive-frequency pole. The resulting branch-resolved spectral propagator is
\begin{equation}\label{spectralpoleform}
    G_{{\bf k},\mu}^{\rho}(y)=\frac{i}{2E_{\bf k}}\Big[R^+_{\bf k}\,e^{iE^+_{\bf k}y}e^{-\Gamma_{\bf k}^{+}|y|/2}
    +R^-_{\bf k}\,e^{-iE^-_{\bf k}y}e^{-\Gamma_{\bf k}^{-}|y|/2}\Big],
\end{equation}
with the residue matrices
\begin{equation}\label{residuematrices}
    R^+_{\bf k}\equiv E_{\bf k}\gamma^0+\vec k\cdot\vec\gamma-M=-(\slashed k+M)\big|_{\omega=-E_{\bf k}},\qquad
    R^-_{\bf k}\equiv E_{\bf k}\gamma^0-\vec k\cdot\vec\gamma+M=(\slashed k+M)\big|_{\omega=E_{\bf k}}.
\end{equation}
Equation~(\ref{spectralpoleform}) is organized according to a definite power counting in the self-energy, which we use throughout. The shifts of the pole positions and the widths are of first order in the self-energy, but they accumulate in the phases over times of order \(1/\Gamma^\pm_{\bf k}\); they are therefore resummed in the exponents, which contain the full \(E^\pm_{\bf k}\) and \(\Gamma^\pm_{\bf k}\). The amplitudes, i.e.\ the residue factors and the Dirac matrices, are evaluated to leading order, on the free mass shell. Their corrections are of relative order \((\Omega^\pm_{\bf k}-E_{\bf k})/E_{\bf k}\), \(\partial_\omega\Omega_{\bf k}(\omega)^2/E_{\bf k}\) and \(\Gamma^\pm_{\bf k}/E_{\bf k}\), and are neglected consistently (appendix~\ref{app:poles}). Within this approximation the equal-time condition \(G^{\rho}_{{\bf k},\mu}(0)=i\gamma^0\) holds exactly, since \(R^+_{\bf k}+R^-_{\bf k}=2E_{\bf k}\gamma^0\).

The two branches are related by charge conjugation, which interchanges fermions and antifermions and maps the grand-canonical state, Eq.~(\ref{bathdensitymatrix}), onto the one with \(\mu\to-\mu\). For a charge-conjugation invariant interaction, we therefore require the self-energy coefficients to satisfy
\begin{align}\label{Csymcoeff}
    \text{Re}\,a_{\bf k}(-\omega;-\mu)&=\text{Re}\,a_{\bf k}(\omega;\mu), &
    \text{Im}\,a_{\bf k}(-\omega;-\mu)&=-\text{Im}\,a_{\bf k}(\omega;\mu),\nonumber\\
    \text{Re}\,b_{\bf k}(-\omega;-\mu)&=-\text{Re}\,b_{\bf k}(\omega;\mu), &
    \text{Im}\,b_{\bf k}(-\omega;-\mu)&=\text{Im}\,b_{\bf k}(\omega;\mu),\\
    \text{Re}\,c_{\bf k}(-\omega;-\mu)&=\text{Re}\,c_{\bf k}(\omega;\mu), &
    \text{Im}\,c_{\bf k}(-\omega;-\mu)&=-\text{Im}\,c_{\bf k}(\omega;\mu),\nonumber
\end{align}
where the second argument makes explicit the dependence on the chemical potential of the reservoir. These relations imply that the dispersion and width functions are invariant under the combined transformation,
\begin{equation}\label{Csymomega}
    \Omega_{\bf k}(-\omega;-\mu)=\Omega_{\bf k}(\omega;\mu),\qquad
    \Gamma_{\bf k}(-\omega;-\mu)=\Gamma_{\bf k}(\omega;\mu).
\end{equation}
Inserting Eq.~(\ref{Csymomega}) into the definition, Eq.~(\ref{branchdef}), the antifermion condition \(\Omega^+_{\bf k}=\Omega_{\bf k}(-\Omega^+_{\bf k};\mu)=\Omega_{\bf k}(\Omega^+_{\bf k};-\mu)\) coincides with the fermion condition at \(-\mu\). Hence
\begin{equation}\label{Csymbranches}
    \Omega^{+}_{\bf k}(\mu)=\Omega^{-}_{\bf k}(-\mu),\qquad
    \Gamma^{+}_{\bf k}(\mu)=\Gamma^{-}_{\bf k}(-\mu),\qquad
    E^{+}_{\bf k}(\mu)=E^{-}_{\bf k}(-\mu),
\end{equation}
i.e.\ reversing the sign of the chemical potential interchanges the fermion and antifermion branches. In particular, at \(\mu=0\) the two branches coincide, \(\Omega^+_{\bf k}=\Omega^-_{\bf k}\) and \(\Gamma^+_{\bf k}=\Gamma^-_{\bf k}\).

If the reservoir self-energy does not depend explicitly on \(\mu\), so that the chemical potential enters only through the phase, Eq.~(\ref{sigmamu}), Eq.~(\ref{Csymbranches}) gives \(\Omega^+_{\bf k}=\Omega^-_{\bf k}\equiv\Omega\) and \(\Gamma^+_{\bf k}=\Gamma^-_{\bf k}\equiv\Gamma\). In this degenerate-branch limit
\begin{equation}\label{spectralchargelimit}
G_{{\bf k},\mu}^{\rho}(y) = e^{i\mu y}e^{-\Gamma |y|/2}\Big[i\gamma^0\cos(\Omega y)+\frac{M-\vec k\cdot\vec\gamma}{E_{\bf k}}\sin(\Omega y)\Big].
\end{equation}

Equation~(\ref{spectralbreitwigner}) displays the Breit--Wigner spectral weight, while Eq.~(\ref{spectralchargelimit}) is the degenerate-branch time-domain limit. These results provide the spectral input for the statistical propagator.

Equation~(\ref{spectralpoleform}) displays the branch-resolved form before the degenerate-branch limit is taken. The first term carries the antifermion phase \(e^{iE^+_{\bf k}y}\) and damping rate \(\Gamma_{\bf k}^{+}\), while the second carries the fermion phase \(e^{-iE^-_{\bf k}y}\) and damping rate \(\Gamma_{\bf k}^{-}\). Since \(e^{iE^+_{\bf k}y}=e^{i\mu y}e^{i\Omega^+_{\bf k}y}\) and \(e^{-iE^-_{\bf k}y}=e^{i\mu y}e^{-i\Omega^-_{\bf k}y}\), the explicit shift of the branch energies amounts to the common phase \(e^{i\mu y}\), and the relative phase of the two branches, \((E^+_{\bf k}+E^-_{\bf k})y=(\Omega^+_{\bf k}+\Omega^-_{\bf k})y\), does not depend on it. The chemical potential affects the relative fermion--antifermion phase only through the dependence of the reservoir self-energy on \(\mu\), which shifts the sum \(\Omega^+_{\bf k}+\Omega^-_{\bf k}\); the same dependence splits \(\Omega^+_{\bf k}\) from \(\Omega^-_{\bf k}\) and \(\Gamma^+_{\bf k}\) from \(\Gamma^-_{\bf k}\).

\section{Statistical propagator and analytical solution}
\label{s3}
\label{sec:statistical}
The statistical propagator obeys the second Kadanoff--Baym equation at finite density, Eq.~(\ref{firstKBequationmu}), which we rewrite as
\begin{align}
\label{secondKBequationfinitemu}
    \big(i\gamma^0(\partial_{t_1}-i\mu)-\vec k\cdot\vec\gamma-M\big)G^{F}_{{\bf k},\mu}(t_1,t_2)-&\int_{t_i}^{t_1}dt'\Sigma^{\rho}_{{\bf k},\mu}(t_1-t')G^{F}_{{\bf k},\mu}(t',t_2)\nonumber \\&=-\int_{t_i}^{t_2}dt'\Sigma^{F}_{{\bf k},\mu}(t_1-t')G^{\rho}_{{\bf k},\mu}(t'-t_2).
\end{align}
As in the finite-density scalar analysis~\cite{Mendizabal:2025abc}, the shifted branch energies \(E^{\pm}_{\bf k}\)
defined in the spectral solution are also the arguments selected by the KMS
relation for the statistical propagator. For the quantities defined with the grand-canonical generator \(\hat K=\hat H-\mu\hat{\mathcal Q}\) introduced in section~\ref{Sec1}, the KMS relation carries \(\tanh(\beta\omega/2)\), and the poles of \(G^{\rho}_{{\bf k},\mu}\) lie at \(\omega=E^-_{\bf k}\) (fermion) and \(\omega=-E^+_{\bf k}\) (antifermion); the sign of the antifermion argument is absorbed in the corresponding residue. Equivalently, with the quantities defined with \(\hat H\), the factor \(\tanh[\beta(\omega-\mu)/2]\) is evaluated at \(\omega=\Omega^-_{\bf k}\) and \(\omega=-\Omega^+_{\bf k}\). The corresponding finite-density Fermi
weights are
\begin{equation}\label{fermionthermalweights}
    N_{\pm}^{F}({\bf k},\mu)
    =1-2n_F\!\left(E^{\pm}_{\bf k}\right)
    =\tanh\!\left[\frac{\beta E^{\pm}_{\bf k}}{2}\right],
    \qquad
    n_F(E^{\pm}_{\bf k})=\frac{1}{e^{\beta E^{\pm}_{\bf k}}+1}.
\end{equation}
Without loss of generality, we set $t_i=0$ from now on. As usual, the statistical propagator is written as the sum of a homogeneous and
an inhomogeneous contribution \cite{Anisimov:2008dz,Mendizabal:2025abc},
\[
    G_{{\bf k},\mu}^{F}(t_1,t_2)=G_{{\bf k},\mu}^{H}(t_1,t_2)+G_{{\bf k},\mu}^{I}(t_1,t_2).
\]
The inhomogeneous part is fixed by the thermal reservoir through the finite-density KMS relation, while the homogeneous part propagates the initial conditions of the statistical correlator. Thermal initial conditions correspond to choosing this initial correlator from the same grand-canonical ensemble as the reservoir. We therefore write
\begin{equation}
    G_{{\bf k},\mu}^{F}(0,0)
    =G_{{\bf k},\mu,{\rm th}}^{F}(0,0)+\delta G_{{\bf k},\mu}^{F}(0,0),
\end{equation}
with \(\delta G_{{\bf k},\mu}^{F}(0,0)=0\) for an initially thermal state. Nonzero \(\delta G_{{\bf k},\mu}^{F}(0,0)\) is the independent initial-condition memory transported by the homogeneous solution. Note that the homogeneous solution does not vanish for thermal initial data: it propagates \(G_{{\bf k},\mu,{\rm th}}^{F}(0,0)\) and cancels the transient terms of the inhomogeneous solution that depend on \(t_1+t_2\), so that, within the quasiparticle approximation and for the factorized initial state assumed here, the full \(G^{F}_{{\bf k},\mu}\) is then time-translation invariant. This is the fermionic analogue of the separation used in the scalar case: the reservoir fixes the KMS weights, whereas only departures from those thermal initial data generate a transient memory term in the full statistical propagator. 
The inhomogeneous solution \(G_{{\bf k},\mu}^{I}(t_1,t_2)\) can be written as 
\begin{align}\label{gInonequichem}
     G_{{\bf k},\mu}^{I}(t_1,t_2)=&\int\frac{d\omega}{2\pi}\bigg(\int_{t_i}^{t_1}dt'G_{{\bf k},\mu}^{\rho}(t_1-t')e^{i\omega(t_1-t')}\bigg)\Sigma_{{\bf k},\mu}^{F}(\omega)\nonumber\\
     &\times\bigg(\int_{t_i}^{t_2}dt''G_{{\bf k},\mu}^{\rho}(t''-t_2)e^{-i\omega(t_2-t'')}\bigg)e^{-i\omega(t_1-t_2)}\ .
 \end{align}
 In this formulation, the chemical potential enters through the spectral propagators \(G^{\rho}_{{\bf k},\mu}\) and the self-energy \(\Sigma^{F}_{{\bf k},\mu}(\omega)\), which is the Fourier transform of Eq.~(\ref{sigmamu}) and therefore depends on \(\omega+\mu\), \(\Sigma^{F}_{{\bf k},\mu}(\omega)=\Sigma^{F}_{\bf k}(\omega+\mu)\). With the initial time set to \(t_i=0\), the inhomogeneous solution vanishes at the initial time, \(G^I_{{\bf k},\mu}(0,t_2)=G^I_{{\bf k},\mu}(t_1,0)=0\), so that the initial data are carried entirely by the homogeneous solution. Defining $y_1\equiv t_1-t'$ and $y_2\equiv t_2-t''$:
\begin{align}
    H^1_{\mu}(\omega,t_1)\equiv&\int_{0}^{t_1}dy_1G_{{\bf k},\mu}^{\rho}(y_1)e^{i\omega y_1},\\
    H^2_{\mu}(\omega,t_2)\equiv&\int_{0}^{t_2}dy_2G_{{\bf k},\mu}^{\rho}(-y_2)e^{-i\omega y_2},
\end{align}
we find that:
\begin{equation}\label{h1mu}
    H^1_{\mu}(\omega,t_1)=\frac{1}{2E_{\bf k}}\Bigg[
    R^+_{\bf k}\,\frac{e^{i(\omega+E^+_{\bf k}+i\Gamma^+_{\bf k}/2)t_1}-1}{\omega+E^+_{\bf k}+i\Gamma^+_{\bf k}/2}
    +R^-_{\bf k}\,\frac{e^{i(\omega-E^-_{\bf k}+i\Gamma^-_{\bf k}/2)t_1}-1}{\omega-E^-_{\bf k}+i\Gamma^-_{\bf k}/2}\Bigg],
\end{equation}
and
\begin{equation}\label{h2mu}
    H^2_{\mu}(\omega,t_2)=\frac{1}{2E_{\bf k}}\Bigg[
    R^+_{\bf k}\,\frac{e^{i(-\omega-E^+_{\bf k}+i\Gamma^+_{\bf k}/2)t_2}-1}{-\omega-E^+_{\bf k}+i\Gamma^+_{\bf k}/2}
    +R^-_{\bf k}\,\frac{e^{i(-\omega+E^-_{\bf k}+i\Gamma^-_{\bf k}/2)t_2}-1}{-\omega+E^-_{\bf k}+i\Gamma^-_{\bf k}/2}\Bigg].
\end{equation}
We can write
\begin{equation}
    G_{{\bf k},\mu}^{I}(t_1,t_2)=\int_{-\infty}^{\infty}\frac{d\omega}{2\pi}H^1_{\mu}(\omega,t_1)\Sigma_{{\bf k},\mu}^{F}(\omega)H^2_{\mu}(\omega,t_2)e^{-i\omega(t_1-t_2)}.
\end{equation}
The product of $H^1$ and $H^2$ gives rise to terms with different pole structures. Inserting Eqs.~(\ref{h1mu}) and (\ref{h2mu}), we obtain
\begin{align}\label{gIpolepairs}
    G_{{\bf k},\mu}^{I}(t_1,t_2)=&-\frac{1}{4E_{\bf k}^2}\sum_{a,b=\pm}\int_{-\infty}^{\infty}\frac{d\omega}{2\pi}\,e^{-i\omega(t_1-t_2)}\,R^a_{\bf k}\,\Sigma_{{\bf k},\mu}^{F}(\omega)\,R^b_{\bf k}\nonumber\\
    &\times\frac{\big(e^{i\zeta^a_{\bf k}(\omega)t_1}-1\big)\big(e^{-i\zeta^{b*}_{\bf k}(\omega)t_2}-1\big)}{\zeta^a_{\bf k}(\omega)\,\zeta^{b*}_{\bf k}(\omega)}\nonumber\\
    \equiv&\,G_{{\bf k},\mu}^{I,1}(t_1,t_2)+G_{{\bf k},\mu}^{I,2}(t_1,t_2)+G_{{\bf k},\mu}^{I,\times}(t_1,t_2),
\end{align}
where
\begin{equation}\label{zetadef}
    \zeta^+_{\bf k}(\omega)\equiv\omega+E^+_{\bf k}+i\Gamma^+_{\bf k}/2,\qquad
    \zeta^-_{\bf k}(\omega)\equiv\omega-E^-_{\bf k}+i\Gamma^-_{\bf k}/2,
\end{equation}
and we used that, for real \(\omega\), the denominators of \(H^2_\mu\) are \(-\omega-E^+_{\bf k}+i\Gamma^+_{\bf k}/2=-\zeta^{+*}_{\bf k}(\omega)\) and \(-\omega+E^-_{\bf k}+i\Gamma^-_{\bf k}/2=-\zeta^{-*}_{\bf k}(\omega)\). The diagonal terms \(a=b=+\) and \(a=b=-\) define \(G_{{\bf k},\mu}^{I,1}\) (antifermion) and \(G_{{\bf k},\mu}^{I,2}\) (fermion), respectively, while \(G_{{\bf k},\mu}^{I,\times}\) collects the cross terms \(a\neq b\), which mix the two branches. Since \(\Sigma^{F}\) is of the order of \(\Gamma\), the diagonal terms, whose poles \(\zeta^a_{\bf k}\) and \(\zeta^{a*}_{\bf k}\) are complex conjugate pairs separated only by \(i\Gamma^a_{\bf k}\), give the leading narrow-width contribution, enhanced by \(1/\Gamma^a_{\bf k}\). In the cross terms the two poles are separated by \(E^+_{\bf k}+E^-_{\bf k}=\Omega^+_{\bf k}+\Omega^-_{\bf k}\simeq2E_{\bf k}\), so that they lack this enhancement and oscillate with the frequency \(E^+_{\bf k}+E^-_{\bf k}\). Estimating the \(\omega\)-integral, \(G_{{\bf k},\mu}^{I,\times}\) is suppressed relative to the diagonal terms by a factor of order \(\Gamma^\pm_{\bf k}/(2E_{\bf k})\). In the regime \(\Gamma^\pm_{\bf k}\ll E^+_{\bf k}+E^-_{\bf k}\) considered here, it is therefore of the same order as the amplitude corrections neglected in the power counting of section~\ref{sec:spectral}, and we consistently omit it below. These cross terms are generated by the reservoir convolution; they must be distinguished from the fermion--antifermion coherence that may be present in the initial data, which is transported by the homogeneous solution (appendix~\ref{app:homogeneous}).

The statistical self-energy is related to the spectral one by the KMS relation, which for the quantities defined with \(\hat K\) reads
\begin{align}\label{sigmaKMS}
    \Sigma_{{\bf k},\mu}^{F}(\omega)&=-\frac{i}{2}\tanh\Big(\frac{\beta\omega}{2}\Big)\Sigma_{{\bf k},\mu}^{\rho}(\omega),\nonumber\\
    \Sigma_{{\bf k},\mu}^{\rho}(\omega)&=\text{Disc}\,\Sigma^R_{\bf k}(\omega+\mu)=2i\,\text{Im}\big[a_{\bf k}\slashed k+b_{\bf k}\slashed u+c_{\bf k}\big]_{\omega+\mu}.
\end{align}
At the two quasiparticle poles the hyperbolic tangent is precisely the branch weight \(N_+^F\) or \(N_-^F\) defined in Eq.~(\ref{fermionthermalweights}). This is the fermionic version of the shifted KMS assignment: the thermal factor is evaluated on the grand-canonical energy of the excitation, not on the unshifted pole frequency alone.

In the narrow-width approximation, \(\Sigma^{F}_{{\bf k},\mu}(\omega)\) varies slowly on the scale \(\Gamma^\pm_{\bf k}\) and can be evaluated at the pole of each diagonal term, \(\omega=-E^+_{\bf k}\) or \(\omega=E^-_{\bf k}\). The remaining \(\omega\)-integral runs over the Lorentzian \(1/|\zeta^a_{\bf k}(\omega)|^2\) and can be performed exactly for each of the four terms obtained by expanding the product of exponentials in Eq.~(\ref{gIpolepairs}). With \(y=t_1-t_2\), one obtains
\begin{align}\label{g1muk}
    G_{{\bf k},\mu}^{I,1}(t_1,t_2)=&\frac{e^{iE_{\bf k}^+y}}{4E_{\bf k}^2\,\Gamma_{\bf k}^+}\,R^+_{\bf k}\,\Sigma_{{\bf k},\mu}^{F}(-E_{\bf k}^+)\,R^+_{\bf k}
    \Big[e^{-\frac{\Gamma_{\bf k}^+}{2}(t_1+t_2)}-e^{-\frac{\Gamma_{\bf k}^+}{2}|y|}\Big],
\end{align}
and
\begin{align}\label{g2muk}
    G_{{\bf k},\mu}^{I,2}(t_1,t_2)=&\frac{e^{-iE_{\bf k}^-y}}{4E_{\bf k}^2\,\Gamma_{\bf k}^-}\,R^-_{\bf k}\,\Sigma_{{\bf k},\mu}^{F}(E_{\bf k}^-)\,R^-_{\bf k}
    \Big[e^{-\frac{\Gamma_{\bf k}^-}{2}(t_1+t_2)}-e^{-\frac{\Gamma_{\bf k}^-}{2}|y|}\Big].
\end{align}
In accordance with the power counting, the residue matrices are evaluated on the free mass shell, where \((\slashed k+M)\gamma^\nu(\slashed k+M)=2k^\nu(\slashed k+M)\). Together with Eq.~(\ref{sigmaKMS}) and the definition of \(\Gamma_{\bf k}(\omega)\), this gives
\begin{align}\label{residueplus}
    R^+_{\bf k}\,\Sigma_{{\bf k},\mu}^{F}(-E_{\bf k}^+)\,R^+_{\bf k}&=E_{\bf k}\,\Gamma_{\bf k}^+\,N_+^F({\bf k},\mu)\,R^+_{\bf k},
\end{align}
and
\begin{align}\label{residueminus}
    R^-_{\bf k}\,\Sigma_{{\bf k},\mu}^{F}(E_{\bf k}^-)\,R^-_{\bf k}&=-E_{\bf k}\,\Gamma_{\bf k}^-\,N_-^F({\bf k},\mu)\,R^-_{\bf k}.
\end{align}
The inhomogeneous solution of the statistical propagator is
\begin{align}\label{gIt1t2}
    G_{{\bf k},\mu}^{I}(t_1,t_2)
    \simeq&\,\frac{N_+^F({\bf k},\mu)}{4E_{\bf k}}\,
    e^{iE_{\bf k}^+y}\Big[e^{-\frac{\Gamma_{\bf k}^+}{2}(t_1+t_2)}
    -e^{-\frac{\Gamma_{\bf k}^+}{2}|y|}\Big]R^+_{\bf k}\nonumber\\
    &-\frac{N_-^F({\bf k},\mu)}{4E_{\bf k}}\,
    e^{-iE_{\bf k}^-y}\Big[e^{-\frac{\Gamma_{\bf k}^-}{2}(t_1+t_2)}
    -e^{-\frac{\Gamma_{\bf k}^-}{2}|y|}\Big]R^-_{\bf k}.
\end{align}
The two diagonal terms carry the antifermion and fermion branches, with the thermal weights \(N^F_\pm\) fixed by the reservoir. At late times, \(t_1+t_2\to\infty\) at fixed \(y\), they coincide, to the retained on-shell accuracy, with the KMS relation \(G^{F}_{{\bf k},\mu}=-\frac{i}{2}\tanh(\beta\omega/2)\,G^{\rho}_{{\bf k},\mu}\) applied pole by pole to Eq.~(\ref{spectralpoleform}). This agreement requires the residues of the spectral and statistical propagators to be evaluated at the same order. Replacing the thermal factor \(\tanh(\beta\omega/2)\) by its pole value introduces absolute corrections of order \(\Gamma^\pm_{\bf k}/T\) in that factor across each spectral peak, since its variation is \(\delta N\simeq(\delta\omega/2T)\,{\rm sech}^2(E^\pm_{\bf k}/2T)\); relative estimates require qualification near its zero, at the Fermi surface \(E^-_{\bf k}\simeq0\). These corrections add to the first-order corrections to the amplitudes, so that the frequency-dependent KMS relation is reproduced only to this accuracy. In contrast, the cancellation of transients discussed below is algebraically exact within the projected quasiparticle ansatz.

As an example, consider degenerate branches, \(\Omega^+_{\bf k}=\Omega^-_{\bf k}\equiv\Omega\) and \(\Gamma^+_{\bf k}=\Gamma^-_{\bf k}\equiv\Gamma\), so that \(E^\pm_{\bf k}=\Omega\pm\mu\) and \(N^F_\pm=\tanh[\beta(\Omega\pm\mu)/2]\). Defining the average and the asymmetry of the branch weights,
\begin{equation}\label{Nbardef}
    \bar N^F\equiv\frac{N^F_++N^F_-}{2},\qquad \Delta N^F\equiv\frac{N^F_+-N^F_-}{2},
\end{equation}
and inserting \(R^\pm_{\bf k}\) from Eq.~(\ref{residuematrices}), the diagonal part of Eq.~(\ref{gIt1t2}) becomes
\begin{align}\label{gIexample}
    G_{{\bf k},\mu}^{I}(t_1,t_2)\simeq&\,\frac{e^{i\mu y}}{2}\Bigg[\gamma^0\Big(\Delta N^F\cos(\Omega y)+i\bar N^F\sin(\Omega y)\Big)\nonumber\\
    &\qquad+\frac{\vec k\cdot\vec\gamma-M}{E_{\bf k}}\Big(\bar N^F\cos(\Omega y)+i\Delta N^F\sin(\Omega y)\Big)\Bigg]\nonumber\\
    &\times\Big[e^{-\frac{\Gamma}{2}(t_1+t_2)}-e^{-\frac{\Gamma}{2}|y|}\Big].
\end{align}
Besides the common phase, the chemical potential enters through the thermal weights. At equal times and late times, \(G^{F}_{{\bf k},\mu}(t,t)\to-\frac12\big[\gamma^0\Delta N^F+\bar N^F(\vec k\cdot\vec\gamma-M)/E_{\bf k}\big]\); the \(\gamma^0\) component is proportional to the fermion--antifermion asymmetry \(\Delta N^F\) and vanishes for \(\mu=0\). In that case \(N^F_\pm=\tanh(\beta\Omega/2)\equiv N^F\), and Eq.~(\ref{gIexample}) reduces to
\begin{equation}\label{gIexamplemu0}
    G_{{\bf k}}^{I}(t_1,t_2)\simeq\frac{N^F}{2}\Big[i\gamma^0\sin(\Omega y)+\frac{\vec k\cdot\vec\gamma-M}{E_{\bf k}}\cos(\Omega y)\Big]\Big[e^{-\frac{\Gamma}{2}(t_1+t_2)}-e^{-\frac{\Gamma}{2}|y|}\Big],
\end{equation}
whose late-time, equal-time limit, \(N^F(M-\vec k\cdot\vec\gamma)/(2E_{\bf k})\), is the equilibrium value of the free statistical propagator. Together with Eq.~(\ref{spectralchargelimit}), this reproduces, to the accuracy considered here, the spectral function and the memory integral of the zero-density solution for a heavy Majorana neutrino in Ref.~\cite{Anisimov:2010aq}, up to the charge-conjugation matrix associated with the Majorana field.

The final solution for $G^{F}_{{\bf k},\mu}(t_1,t_2)$ also includes the homogeneous solution \(G_{{\bf k},\mu}^{H}(t_1,t_2)\) that satisfies
\begin{equation}\label{homeq}
    \big(i\gamma^0(\partial_{t_1}-i\mu)-\vec k\cdot\vec\gamma-M\big)G_{{\bf k},\mu}^{H}(t_1,t_2)-\int_{0}^{t_1}dt'\,\Sigma^{\rho}_{{\bf k},\mu}(t_1-t')G_{{\bf k},\mu}^{H}(t',t_2)=0,
\end{equation}
with \(G_{{\bf k},\mu}^{H}(0,0)=G_{{\bf k},\mu}^{F}(0,0)\), since the inhomogeneous solution vanishes at the initial time.
Following \cite{Anisimov:2008dz}, the homogeneous solution takes the form:
\begin{equation}\label{ghomformal}
    G_{{\bf k},\mu}^{H}(t_1,t_2)=-G_{{\bf k},\mu}^{\rho}(t_1)\gamma^0G_{{\bf k},\mu}^{F}(0,0)\gamma^0G_{{\bf k},\mu}^{\rho}(-t_2),
\end{equation}
so that
\begin{equation}\label{fulgplus}
    G_{{\bf k},\mu}^{F}(t_1,t_2)=G_{{\bf k},\mu}^{H}(t_1,t_2)+G_{{\bf k},\mu}^{I}(t_1,t_2).
\end{equation}
Equation~(\ref{ghomformal}) satisfies Eq.~(\ref{homeq}) in \(t_1\), because \(G^{\rho}_{{\bf k},\mu}(t_1)\) obeys the spectral equation (\ref{KB1}), and it reproduces the initial condition, since \(G^{\rho}_{{\bf k},\mu}(0)=i\gamma^0\). For thermal initial data, \(G_{{\bf k},\mu}^{F}(0,0)=G_{{\bf k},\mu,{\rm th}}^{F}(0,0)\), the homogeneous solution cancels the terms of Eq.~(\ref{gIt1t2}) that depend on \(t_1+t_2\), and \(G^{F}_{{\bf k},\mu}\) becomes stationary, depending only on \(y=t_1-t_2\). This statement holds within the power counting adopted here and for a factorized initial state; it does not account for initial system--reservoir correlations~\cite{Garny:2009ni}. Within the power counting adopted here this holds also for split branches. With the free-shell residue matrices one has \(R^\pm_{\bf k}\gamma^0R^\pm_{\bf k}=2E_{\bf k}R^\pm_{\bf k}\) and \(R^+_{\bf k}\gamma^0R^-_{\bf k}=R^-_{\bf k}\gamma^0R^+_{\bf k}=0\), so that inserting Eq.~(\ref{spectralpoleform}) and the late-time equal-time value of Eq.~(\ref{gIt1t2}) into Eq.~(\ref{ghomformal}) gives
\begin{align}\label{ghomthermal}
    G_{{\bf k},\mu}^{H}(t_1,t_2)=&-\frac{N_+^F({\bf k},\mu)}{4E_{\bf k}}\,e^{iE^+_{\bf k}y}e^{-\frac{\Gamma^+_{\bf k}}{2}(t_1+t_2)}R^+_{\bf k}
    +\frac{N_-^F({\bf k},\mu)}{4E_{\bf k}}\,e^{-iE^-_{\bf k}y}e^{-\frac{\Gamma^-_{\bf k}}{2}(t_1+t_2)}R^-_{\bf k},
\end{align}
which cancels the terms of Eq.~(\ref{gIt1t2}) that depend on \(t_1+t_2\), branch by branch and for \(\Omega^+_{\bf k}\neq\Omega^-_{\bf k}\), \(\Gamma^+_{\bf k}\neq\Gamma^-_{\bf k}\).

The initial statistical correlator is a Dirac matrix and may contain both
branch-diagonal occupation perturbations and off-diagonal fermion--antifermion
correlations. Such particle--antiparticle coherence has been studied in quantum kinetic
theories based on the coherent quasiparticle approximation~\cite{Herranen:2008hi,Herranen:2008hu}
and, for flavour-mixing fermions, in Ref.~\cite{Jukkala:2021sku}. Appendix~\ref{app:homogeneous} gives a residue-based
parametrization of these data and the corresponding nonthermal homogeneous
solution.


\section{Unequal branches in a charge-conserving Yukawa model}
\label{sec:example}

\subsection{The model}
We consider a fermion \(\Psi\) of mass \(M\) coupled to a reservoir consisting of a Dirac fermion \(\chi\) of mass \(m_\chi\), which carries the same charge as \(\Psi\), and a neutral scalar \(\phi\) of mass \(m_\phi\),
\begin{equation}\label{yukawamodel}
    \mathcal L_{\rm int}=g\,\bar\Psi\chi\phi+g\,\bar\chi\Psi\phi .
\end{equation}
The interaction conserves the total charge \(\hat{\mathcal Q}=\hat{\mathcal Q}_\Psi+\hat{\mathcal Q}_\chi\), and the reservoir particles \(\chi\) and antiparticles \(\bar\chi\) are distributed with \(n_F(E\mp\mu)\). For \(M>m_\chi+m_\phi\), the leading contribution to the widths comes from the decays \(\Psi\to\chi\phi\) and \(\bar\Psi\to\bar\chi\phi\) and their inverse processes. At one loop,
\begin{align}\label{yukawawidths}
    \Gamma^\mp_{\bf k}&=\frac{M}{E_{\bf k}}\,\Gamma_0\,
    \frac{1}{E_+-E_-}\int_{E_-}^{E_+}dE\,\Big[1-n_F(E\mp\mu)+n_B(E_{\bf k}-E)\Big],\nonumber\\
    \Gamma_0&=\frac{g^2p_*}{8\pi M^2}\Big[(M+m_\chi)^2-m_\phi^2\Big],
\end{align}
where \(p_*\) is the momentum of \(\chi\) in the rest frame of the decaying particle, with energy \(E_*\), and \(E_\pm=(E_{\bf k}E_*\pm|\vec k|p_*)/M\) are the kinematic limits of the energy of \(\chi\) in the reservoir frame. The upper sign refers to the fermion branch, whose decay into \(\chi\) is Pauli blocked by the occupation \(n_F(E-\mu)\), and the lower sign to the antifermion branch, blocked by \(n_F(E+\mu)\). The derivation and a closed form of Eq.~(\ref{yukawawidths}) are given in appendix~\ref{app:widths}. Equation~(\ref{yukawawidths}) satisfies \(\Gamma^+_{\bf k}(\mu)=\Gamma^-_{\bf k}(-\mu)\), in accordance with Eq.~(\ref{Csymbranches}). The dispersion relations follow from the thermal part of \({\rm Re}\,\Sigma^R_{\bf k}\), obtained at one loop by placing either the \(\chi\) or the \(\phi\) line on shell with the corresponding distribution function; we evaluate it numerically and project it onto \(a_{\bf k}\), \(b_{\bf k}\) and \(c_{\bf k}\); the renormalization prescription, the integrals and the checks are given in appendix~\ref{app:selfenergy}. As a check, for massless particles on the light cone it reproduces the asymptotic thermal mass \(m_\infty^2=g^2(T^2+\mu^2/\pi^2)/8\), with the contributions \(g^2T^2/12\) from the scalar and \(g^2(T^2/24+\mu^2/8\pi^2)\) from the fermion in the loop.

For illustration we choose \(m_\chi=0.2M\), \(m_\phi=0.3M\), \(g=0.3\), \(T=0.5M\) and \(|\vec k|=M\), for which \(\Gamma_{\bf k}(\mu=0)=1.7\times10^{-3}M\), so that all conditions listed in section~\ref{Sec1} are satisfied. For these parameters, a frequency-resolved evaluation confirms the analytical solution at equal and unequal times, with a relative deviation of order \(\bar\Gamma_{\bf k}/(2E_{\bf k})\sim10^{-3}\); see appendix~\ref{app:accuracy}. Figure~\ref{fig:branches} shows the widths and the dispersion shifts of the two branches as functions of \(\mu/T\). The widths are split already at moderate chemical potential: for \(\mu=T\) one finds \(\Gamma^-_{\bf k}=1.43\times10^{-3}M\) and \(\Gamma^+_{\bf k}=1.90\times10^{-3}M\), a relative splitting of about \(30\%\), caused by the Pauli blocking of the fermion decay by the excess of \(\chi\) particles in the reservoir. The dispersion shifts contain both a part even in \(\mu\), which shifts the average \(\Omega^+_{\bf k}+\Omega^-_{\bf k}\), and a part odd in \(\mu\), which splits the branches; for \(\mu=T\), \(\Omega^-_{\bf k}-\Omega^+_{\bf k}=3.2\times10^{-4}M\). In this model, the dominant consequence of the branch splitting on the relaxation time scale is therefore the difference of the widths. In heavy-ion collisions at the lowest beam energies, the quark chemical potential \(\mu_q=\mu_B/3\) can become comparable with the temperature~\cite{Bzdak:2019pkr}, which is the regime in which the model yields width asymmetries of tens of percent. A quantitative estimate for quarks requires the finite-density QCD self-energy, including its soft gauge contributions, and is beyond the scope of this work.

\begin{figure}[htbp]
\centering
\includegraphics[width=\textwidth]{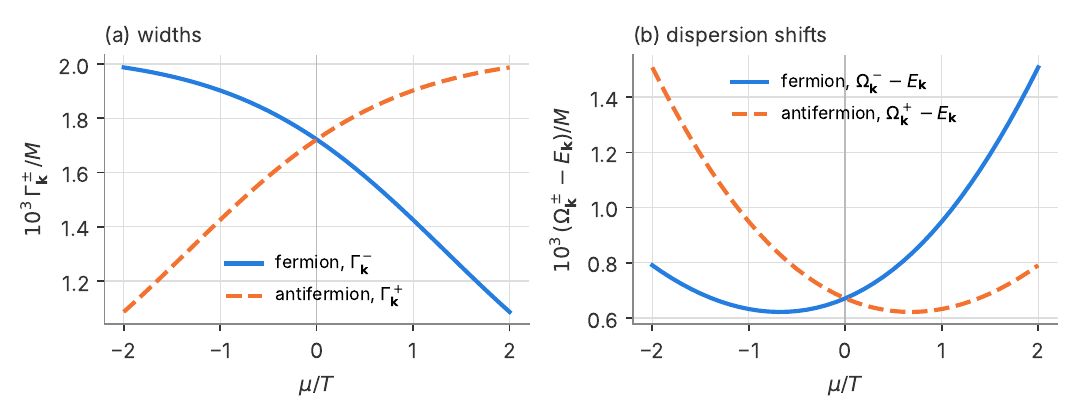}
\caption{Widths (a) and dispersion shifts (b) of the fermion (solid) and antifermion (dashed) branches in the Yukawa model (\ref{yukawamodel}) as functions of \(\mu/T\), for \(m_\chi=0.2M\), \(m_\phi=0.3M\), \(g=0.3\), \(T=0.5M\) and \(|\vec k|=M\). Charge conjugation maps one branch onto the other under \(\mu\to-\mu\).}
\label{fig:branches}
\end{figure}

\subsection{Relaxation of the charge carried by the fermion}
\begin{figure}[htbp]
\centering
\includegraphics[width=0.62\textwidth]{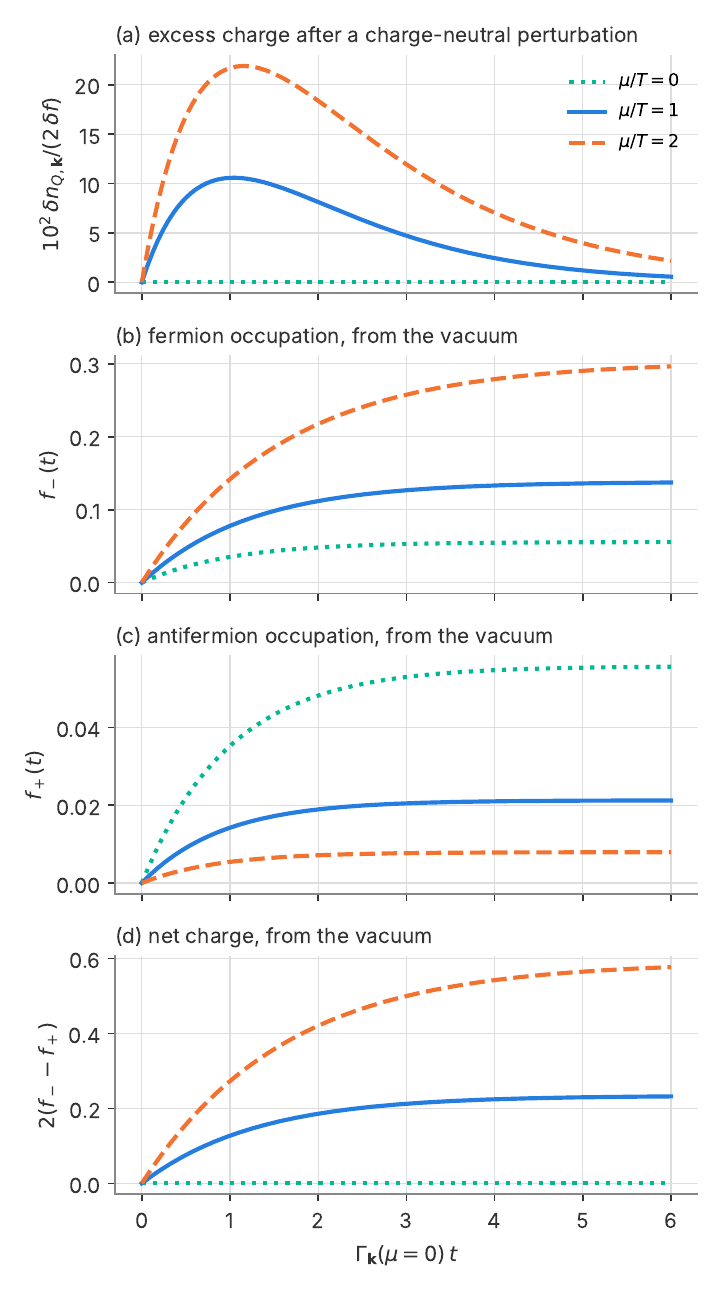}
\caption{Equal-time relaxation in the Yukawa model for \(\mu/T=0\), \(1\) and \(2\). (a) Transient excess charge of the fermion mode relative to equilibrium, Eq.~(\ref{chargerelax}), after a charge-neutral perturbation \(\delta f_+=\delta f_-=\delta f\). (b) Fermion and (c) antifermion occupations, and (d) net charge of the mode, for a fermion prepared in the vacuum, Eq.~(\ref{vacuumfill}). Parameters as in figure~\ref{fig:branches}.}
\label{fig:relaxation}
\end{figure}

The trace of \(\gamma^0\) with the equal-time statistical propagator measures the charge carried by the fermion mode \({\bf k}\). In equilibrium, \(-\operatorname{tr}[\gamma^0G^F_{{\bf k},\mu,{\rm th}}(0,0)]=N^F_+-N^F_-=2(f_--f_+)\), the difference of the fermion and antifermion occupations summed over spins. For branch-diagonal initial data, Eq.~(\ref{ghomdiag}) of appendix~\ref{app:homogeneous} gives the departure from this value,
\begin{equation}\label{chargerelax}
    \delta n_{Q,{\bf k}}(t)\equiv-\operatorname{tr}\big[\gamma^0\,\delta G^{F}_{{\bf k},\mu}(t,t)\big]
    =2\,\delta f_-\,e^{-\Gamma^-_{\bf k}t}-2\,\delta f_+\,e^{-\Gamma^+_{\bf k}t},
\end{equation}
where \(\delta f_\mp=-\delta N_\mp/2\) are the initial shifts of the fermion and antifermion occupations. Consider a charge-neutral perturbation, in which equal numbers of fermions and antifermions are added to the mode, \(\delta f_+=\delta f_-\equiv\delta f\). For \(\Gamma^+_{\bf k}=\Gamma^-_{\bf k}\), as at \(\mu=0\), the fermion then carries no net charge at any time. For split widths, instead,
\begin{equation}
    \delta n_{Q,{\bf k}}(t)=2\,\delta f\,\Big(e^{-\Gamma^-_{\bf k}t}-e^{-\Gamma^+_{\bf k}t}\Big),
\end{equation}
a transient excess charge of the fermionic subsystem relative to equilibrium appears, compensated by an opposite charge carried temporarily by the reservoir. With \(\bar\Gamma_{\bf k}\equiv(\Gamma^+_{\bf k}+\Gamma^-_{\bf k})/2\), it reaches its maximum at \(t_*=\ln(\Gamma^+_{\bf k}/\Gamma^-_{\bf k})/(\Gamma^+_{\bf k}-\Gamma^-_{\bf k})\simeq1/\bar\Gamma_{\bf k}\), with an amplitude of approximately \(2\,\delta f\,(\Gamma^+_{\bf k}-\Gamma^-_{\bf k})/(e\,\bar\Gamma_{\bf k})\). Figure~\ref{fig:relaxation}(a) shows this transient in the Yukawa model. For \(\mu/T=1\) and \(2\), the maximal charge amounts to \(11\%\) and \(22\%\) of \(2\,\delta f\), while it vanishes for \(\mu=0\). This effect is a direct consequence of the unequal branch widths. It is absent at vanishing chemical potential and in the degenerate-width solution of Ref.~\cite{Anisimov:2010aq}. Equation~(\ref{chargerelax}) coincides with the kinetic result obtained from independent relaxation equations, \(\partial_t\delta f_\mp=-\Gamma^\mp_{\bf k}\,\delta f_\mp\), which the two-time solution recovers in its equal-time, branch-diagonal limit. The two-time solution contains more information: it determines the unequal-time correlations, with the phases \(e^{iE^+_{\bf k}y}\) and \(e^{-iE^-_{\bf k}y}\) of the two branches, the full spinor structure of the propagator, and the evolution of initial fermion--antifermion correlations, \(\delta G^F_{{\bf k},\mu,{\rm coh}}\), which have no counterpart in the occupation numbers and are discussed in section~\ref{sec:coherence}.

The same expressions describe how the fermion approaches equilibrium from a state far from it. If the fermion is prepared in the vacuum, \(f^{\rm in}_\pm=0\), the generalization to finite density of the vacuum initial condition considered in Ref.~\cite{Anisimov:2010aq}, then \(\delta N_\pm=1-N^F_\pm\), and Eq.~(\ref{ghomdiag}) together with Eq.~(\ref{thermalinitial}) gives
\begin{equation}\label{vacuumfill}
    f_\pm(t)=f^F_\pm\big(1-e^{-\Gamma^\pm_{\bf k}t}\big),\qquad f^F_\pm=\frac{1-N^F_\pm}{2}=n_F\big(E^\pm_{\bf k}\big).
\end{equation}
Figures~\ref{fig:relaxation}(b) and (c) show the fermion and antifermion occupations, and figure~\ref{fig:relaxation}(d) the corresponding net charge, \(-\operatorname{tr}[\gamma^0G^F_{{\bf k},\mu}(t,t)]=2(f_--f_+)\), obtained from the full solution (\ref{fulgplus}). At \(\mu=0\) fermions and antifermions are produced in equal numbers and the mode remains neutral at all times, as required by charge conjugation. At finite density the fermion branch is populated more strongly and the antifermion branch more weakly, \(f^F_->f^F_+\), and the mode acquires the equilibrium charge \(2(f^F_--f^F_+)\), equal to \(0.23\) and \(0.59\) for \(\mu/T=1\) and \(2\). The two branches fill on their own time scales \(1/\Gamma^\mp_{\bf k}\): since \(\Gamma^+_{\bf k}>\Gamma^-_{\bf k}\) for \(\mu>0\), the antifermion occupation saturates earlier than the fermion occupation.

\subsection{Fermion--antifermion coherence}
\label{sec:coherence}
The equal-time occupations of the two branches evolve as in kinetic theory. The two-time solution also describes correlations between the branches, which have no counterpart in the occupation numbers. To isolate them we use the free-shell projectors onto the two branches,
\begin{equation}\label{projectors}
    \Lambda_\pm\equiv\frac{R^\pm_{\bf k}\gamma^0}{2E_{\bf k}},\qquad
    \Lambda_\pm^2=\Lambda_\pm,\qquad \Lambda_+\Lambda_-=0,\qquad \Lambda_++\Lambda_-=1,
\end{equation}
which follow from \(R^\pm_{\bf k}\gamma^0R^\pm_{\bf k}=2E_{\bf k}R^\pm_{\bf k}\) and \(R^+_{\bf k}\gamma^0R^-_{\bf k}=0\). The blocks \(\Lambda_\pm(G^F\gamma^0)\Lambda_\pm\) contain the antifermion and fermion occupations, while the off-diagonal blocks \(\Lambda_\pm(G^F\gamma^0)\Lambda_\mp\) describe fermion--antifermion coherence. Since \(G^\rho_{{\bf k},\mu}(t)\gamma^0=i\big[\Lambda_+e^{iE^+_{\bf k}t}e^{-\Gamma^+_{\bf k}|t|/2}+\Lambda_-e^{-iE^-_{\bf k}t}e^{-\Gamma^-_{\bf k}|t|/2}\big]\) and the inhomogeneous solution (\ref{gIt1t2}) is branch diagonal, Eq.~(\ref{ghomformal}) gives for the coherence at equal times
\begin{equation}\label{coherenceevol}
    \Lambda_+\big[G^F_{{\bf k},\mu}(t,t)\gamma^0\big]\Lambda_-
    =e^{i(E^+_{\bf k}+E^-_{\bf k})t}\,e^{-\bar\Gamma_{\bf k}t}\;
    \Lambda_+\big[G^F_{{\bf k},\mu}(0,0)\gamma^0\big]\Lambda_- ,
\end{equation}
and the Hermitian conjugate relation for \(\Lambda_-[\ldots]\Lambda_+\). The coherence oscillates at equal times with the frequency \(E^+_{\bf k}+E^-_{\bf k}=\Omega^+_{\bf k}+\Omega^-_{\bf k}\), from which the explicit chemical potential cancels, and decays with the mean width \(\bar\Gamma_{\bf k}\). Such particle--antiparticle coherence is the subject of the quantum kinetic theories of Refs.~\cite{Herranen:2008hi,Herranen:2008hu}; here it follows directly from the homogeneous solution, as for a complex scalar field at finite chemical potential~\cite{Claussen:2026jpg}.

\begin{figure}[htbp]
\centering
\includegraphics[width=\textwidth]{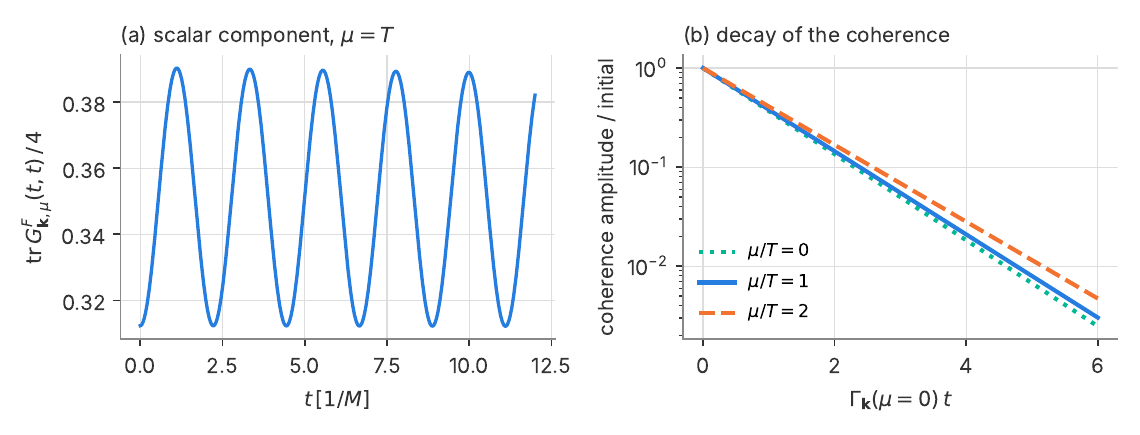}
\caption{Fermion--antifermion coherence after a sudden mass change from \(M'=0.8M\) to \(M\). (a) Scalar component of the equal-time statistical propagator at \(\mu=T\), oscillating with the frequency \(E^+_{\bf k}+E^-_{\bf k}\). (b) Amplitude of the coherence blocks, Eq.~(\ref{coherenceevol}), normalized to its initial value, for three values of \(\mu/T\). Parameters as in figure~\ref{fig:branches}.}
\label{fig:coherence}
\end{figure}

As an example, we consider a sudden change of the mass: the fermion is prepared in the vacuum of a field with mass \(M'\), \(G^F_{{\bf k},\mu}(0,0)=(M'-\vec k\cdot\vec\gamma)/(2E'_{\bf k})\) with \(E'_{\bf k}=\sqrt{\vec k^2+M'^2}\), and evolves with mass \(M\) for \(t>0\). In the basis of the \(M\) quasiparticles this state is not branch diagonal. For \(M'=0.8M\) and the parameters of figure~\ref{fig:branches}, the coherence blocks amount to \(11\%\) of the initial matrix, in the Frobenius norm. Figure~\ref{fig:coherence}(a) shows the resulting oscillation of the scalar component \(\operatorname{tr}G^F_{{\bf k},\mu}(t,t)/4\) at \(\mu=T\), with frequency \(E^+_{\bf k}+E^-_{\bf k}=2.83M\), and figure~\ref{fig:coherence}(b) the decay of the coherence amplitude over the relaxation time scale, which follows Eq.~(\ref{coherenceevol}). The chemical potential enters the decay through \(\bar\Gamma_{\bf k}\): since the Pauli blocking reduces \(\Gamma^-_{\bf k}\) more than it increases \(\Gamma^+_{\bf k}\), the coherence lives longer at finite density, with \(\bar\Gamma_{\bf k}\) smaller by \(11\%\) at \(\mu=2T\) than at \(\mu=0\). The frequency is even in \(\mu\) and changes by less than \(10^{-3}\) over this range.

 \section{Conclusions}
\label{s5}
\label{sec:conclusions}
We have obtained analytical two-time quasiparticle solutions of the fermionic
Kadanoff--Baym equations at finite temperature and nonzero chemical potential.
The chemical potential is conjugate to the total conserved charge of the fermion
and the reservoir, and it is introduced as a constant temporal background field
acting on all charged fields. Within a stationary equilibrium reservoir, the
propagators are resolved into fermion and antifermion branches with effective
energies \(E_{\bf k}^{\pm}=\Omega_{\bf k}^{\pm}\pm\mu\), widths
\(\Gamma_{\bf k}^{\pm}\), and residue matrices \(R^\pm_{\bf k}\), which remain
explicit throughout the solution.

The spectral propagator is a sum of two damped branch contributions with the
correct equal-time normalization. Throughout, the shifts of the pole positions and
the widths are resummed in the exponents, while the amplitudes are kept to leading
order. Within this ansatz, the cancellation of transients for thermal initial data is
algebraically exact, while the equilibrium KMS relation is reproduced to the
retained on-shell accuracy. Using this spectral input, we solved the
inhomogeneous statistical equation, evaluated its branch-diagonal contributions
explicitly, showed that the cross terms between the two branches are suppressed by
\(\Gamma^\pm_{\bf k}/E_{\bf k}\), and separated the result from the homogeneous contribution that
transports the initial data. The reservoir fixes the stationary Fermi--Dirac
weights \(N^F_\pm\), and at late times the solution reduces to the KMS relation
branch by branch. For thermal initial data and a factorized initial state, the homogeneous solution
cancels the transient terms of the inhomogeneous one within the quasiparticle
approximation, whereas branch-diagonal occupation
shifts and optional fermion--antifermion correlations appear only in the
preparation-dependent homogeneous term.

The chemical potential enters the solution in three ways. First, the shifted
time evolution produces a common phase \(e^{i\mu y}\) in the relative time, which
does not affect the relative phase of the two branches. Second, the reservoir
fixes different thermal weights for the two branches; their asymmetry
\(\Delta N^F\) appears in the \(\gamma^0\) component of the equal-time
statistical propagator and vanishes at \(\mu=0\). Third, the dependence of the
reservoir self-energy on \(\mu\) shifts and splits the dispersion and the widths of
the two branches: the average \(\Omega^+_{\bf k}+\Omega^-_{\bf k}\) sets the relative
phase of the branches, while their difference makes them inequivalent, \(\Omega^+_{\bf k}\neq\Omega^-_{\bf k}\) and
\(\Gamma^+_{\bf k}\neq\Gamma^-_{\bf k}\); by charge conjugation, reversing the
sign of \(\mu\) interchanges the two branches. In the degenerate-branch limit the
solutions reduce to the familiar damped quasiparticle propagators multiplied by
the common phase, with finite-density thermal weights.

In a charge-conserving Yukawa model, the Pauli blocking by the charged reservoir
splits the fermion and antifermion widths by about \(30\%\) at \(\mu=T\). As a
consequence, a perturbation that adds equal numbers of fermions and antifermions
generates a transient excess charge of the fermionic subsystem, an effect absent at
vanishing chemical potential and in the degenerate-width solution of
Ref.~\cite{Anisimov:2010aq}; in the equal-time, branch-diagonal limit it coincides
with the kinetic description. Beyond the kinetic description, initial fermion--antifermion coherence oscillates at
equal times with the frequency \(\Omega^+_{\bf k}+\Omega^-_{\bf k}\) and decays with the
mean width, which the chemical potential reduces. A converged frequency-resolved evaluation confirms the
analytical solution at the level of \(\bar\Gamma_{\bf k}/E_{\bf k}\) on the relaxation
time scale, at equal and unequal times.

These results apply in the quasiparticle and narrow-width regime with stationary
self-energies and no backreaction on the reservoir. Center-time-dependent
self-energies, broad spectral structures, and the self-consistent evolution of
the medium lie beyond the present approximation. Extending the branch-resolved
solution to those regimes is a natural direction for studying fermionic
relaxation in dynamical finite-density backgrounds.

\appendix

\section{Conventions}
\label{app:conventions}
We use the metric \(g^{\mu\nu}=\operatorname{diag}(1,-1,-1,-1)\) and the heat-bath
four-velocity \(u^\mu=(1,{\bf 0})\), so that
\begin{equation}
    \slashed k=\gamma^0\omega-\vec\gamma\cdot\vec k,
    \qquad
    \slashed u=\gamma^0.
\end{equation}
Spatial homogeneity allows a Fourier transform in the spatial separation. For
the relative time \(y=t_1-t_2\), our frequency convention is
\begin{equation}
    F(y)=\int_{-\infty}^{\infty}\frac{d\omega}{2\pi}
    e^{-i\omega y}F(\omega).
\end{equation}
All propagators and self-energies are matrices in spinor space, and adjacent
factors denote matrix multiplication. The superscripts \(F\) and \(\rho\) denote the
statistical and spectral correlators defined in
Eqs.~(\ref{plusminusdefinitiosa}) and (\ref{plusminusdefinitiosb}), whereas the superscripts \(\pm\)
on \(E_{\bf k}^{\pm}\), \(\Omega_{\bf k}^{\pm}\), \(\Gamma_{\bf k}^{\pm}\), \(N^F_\pm\) and
\(R^\pm_{\bf k}\) label the antifermion and fermion quasiparticle
branches, respectively. Neither denotes retarded or advanced functions. Quantities with the subscript \(\mu\), such as \(G_{{\bf k},\mu}\) and \(\Sigma_{{\bf k},\mu}\), are defined with the time evolution generated by \(\hat K=\hat H-\mu\hat{\mathcal Q}\), whereas \(\Sigma_{\bf k}\) and \(\Sigma^R_{\bf k}\) are defined with \(\hat H\); they are related by \(\Sigma_{{\bf k},\mu}(\omega)=\Sigma_{\bf k}(\omega+\mu)\), see Eq.~(\ref{sigmamu}).

\section{Narrow-width pole decomposition}
\label{app:poles}
The passage from (\ref{spectralbreitwigner}) to the pole form follows by writing
the scalar part of the retarded denominator as
\begin{equation}
    \mathcal D^R(\omega)=A(\omega)+iB(\omega),
    \qquad
    A(\omega)=\omega^2-\Omega_{\bf k}(\omega)^2,
    \qquad
    B(\omega)=\omega\Gamma_{\bf k}(\omega).
\end{equation}
Its discontinuity is
\begin{equation}
    -2\,\operatorname{Im}\frac{1}{\mathcal D^R(\omega)}
    =\frac{2\omega\Gamma_{\bf k}(\omega)}
    {\left[\omega^2-\Omega_{\bf k}(\omega)^2\right]^2
    +\omega^2\Gamma_{\bf k}(\omega)^2},
\end{equation}
which is the Breit--Wigner weight in (\ref{spectralbreitwigner}). Near the two
quasiparticle poles \(\omega=\Omega^-_{\bf k}\) and \(\omega=-\Omega^+_{\bf k}\), with \(\Omega^\pm_{\bf k}\) and \(\Gamma^\pm_{\bf k}\) defined in (\ref{branchdef})--(\ref{branchwidths}), the retarded denominator becomes
\begin{equation}\label{appfactor}
    \mathcal D^R(\omega)\simeq
    \left(\omega-\Omega_{\bf k}^-+i\Gamma_{\bf k}^-/2\right)
    \left(\omega+\Omega_{\bf k}^++i\Gamma_{\bf k}^+/2\right),
\end{equation}
whereas the advanced denominator is obtained by
\(i\Gamma_{\bf k}^{\pm}\to-i\Gamma_{\bf k}^{\pm}\). The exact scalar residues,
\(1/A'(\Omega^-_{\bf k})\) and \(1/A'(-\Omega^+_{\bf k})\), are signed: they approach
\(+1/(2E_{\bf k})\) at the positive-frequency pole and \(-1/(2E_{\bf k})\) at the
negative-frequency pole. Their magnitudes differ from the free-shell value
\(1/(2E_{\bf k})\) by terms of relative order \((\Omega^\pm_{\bf k}-E_{\bf k})/E_{\bf k}\) and
\(\partial_\omega\Omega_{\bf k}(\omega)^2/E_{\bf k}\), which are of first order in the
self-energy coefficients. Following the power counting stated after
Eq.~(\ref{residuematrices}), the pole positions and widths are kept in full, while the
residues are evaluated to leading order. Neglecting also the term
\(i(\Gamma^-_{\bf k}-\Gamma^+_{\bf k})/2\) in the difference of the pole positions, the
partial-fraction decomposition reads
\begin{equation}
    \frac{1}{\mathcal D^R(\omega)}\simeq
    \frac{1}{2E_{\bf k}}
    \left[
    \frac{1}{\omega-\Omega_{\bf k}^-+i\Gamma_{\bf k}^-/2}
    -\frac{1}{\omega+\Omega_{\bf k}^++i\Gamma_{\bf k}^+/2}
    \right].
\end{equation}
At the negative-frequency pole, the Dirac numerator is, to leading order,
\begin{equation}
    \left.\left(\slashed k+M\right)\right|_{\omega=-E_{\bf k}}
    =-E_{\bf k}\gamma^0-\vec k\cdot\vec\gamma+M,
\end{equation}
and the negative sign of the scalar residue, which appears as the minus sign in the partial
fraction, converts it into the residue matrix \(R^+_{\bf k}\) of Eq.~(\ref{residuematrices}). At the positive-frequency pole,
\begin{equation}
    \left.\left(\slashed k+M\right)\right|_{\omega=E_{\bf k}}
    =E_{\bf k}\gamma^0-\vec k\cdot\vec\gamma+M=R^-_{\bf k}.
\end{equation}
Finally, the retarded--advanced discontinuity obeys
\begin{equation}
    i\int_{-\infty}^{\infty}\frac{d\omega}{2\pi}e^{-i\omega y}
    \left[
    \frac{1}{\omega-\Omega+i\Gamma/2}
    -\frac{1}{\omega-\Omega-i\Gamma/2}
    \right]
    =e^{-i\Omega y}e^{-\Gamma|y|/2}.
\end{equation}
Combining the two poles with the shifted Fourier kernel gives
(\ref{spectralpoleform}).

\section{Homogeneous solution and initial data}
\label{app:homogeneous}
The initial statistical correlator may contain several independent Clifford
structures. In the quasiparticle regime, it is useful to project the initial
departure from equilibrium onto the fermion and antifermion pole branches. The
spectral propagator (\ref{spectralpoleform}) reads, in terms of the residue
matrices (\ref{residuematrices}),
\begin{equation}
    G_{{\bf k},\mu}^{\rho}(y)
    =\frac{i}{2E_{\bf k}}
    \left[
        R^+_{\bf k}e^{iE_{\bf k}^{+}y}e^{-\Gamma_{\bf k}^{+}|y|/2}
        +R^-_{\bf k}e^{-iE_{\bf k}^{-}y}e^{-\Gamma_{\bf k}^{-}|y|/2}
    \right].
\end{equation}
The matrices \(R^\pm_{\bf k}\) are the residues selected by the narrow-width
approximation, not a complete basis for a general spinor correlator. From the
late-time, equal-time limit of Eq.~(\ref{gIt1t2}), the thermal initial matrix is
\begin{equation}\label{thermalinitial}
    G_{{\bf k},\mu,{\rm th}}^{F}(0,0)=N^F_+({\bf k},\mu)\,{\cal B}_+ +N^F_-({\bf k},\mu)\,{\cal B}_-,
\end{equation}
with the branch matrices
\begin{equation}\label{branchmatrices}
    {\cal B}_+=-\frac{R^+_{\bf k}}{4E_{\bf k}},
    \qquad
    {\cal B}_-=\frac{R^-_{\bf k}}{4E_{\bf k}}.
\end{equation}
A branch-diagonal initial state is obtained by replacing the thermal
weights by
\begin{equation}\label{initialweights}
    N_\pm^{\mathrm{in}}({\bf k})
    =1-2f_\pm^{\mathrm{in}}({\bf k})
    =N_\pm^F({\bf k},\mu)+\delta N_\pm({\bf k}),
\end{equation}
where \(f_\pm^{\mathrm{in}}\) are the initial antifermion and fermion
occupations. Since the occupations do not depend on the spin, this parametrization describes a restricted, spin-unpolarized class of branch-diagonal states; spin-dependent occupations would require additional Dirac structures. The corresponding departure from the thermal initial data is
\begin{equation}\label{initialbranch}
    \delta G_{{\bf k},\mu,{\rm diag}}^{F}(0,0)
    =\delta N_+({\bf k})\,{\cal B}_++\delta N_-({\bf k})\,{\cal B}_-.
\end{equation}
Additional spinor structures that are off diagonal in the quasiparticle branches
are collected in \(\delta G_{{\bf k},\mu,{\rm coh}}^{F}(0,0)\). The thermal
initial condition is recovered for \(\delta N_\pm=0\) and
\(\delta G_{{\bf k},\mu,{\rm coh}}^{F}(0,0)=0\). Inserting the departure from
the thermal correlator into Eq.~(\ref{ghomformal}) gives the nonthermal
homogeneous contribution
\begin{equation}\label{ghomt1t2}
    \delta G_{{\bf k},\mu}^{H}(t_1,t_2)
    =-G_{{\bf k},\mu}^{\rho}(t_1)\gamma^0
    \left[
        \delta G_{{\bf k},\mu,{\rm diag}}^{F}(0,0)
        +\delta G_{{\bf k},\mu,{\rm coh}}^{F}(0,0)
    \right]
    \gamma^0G_{{\bf k},\mu}^{\rho}(-t_2).
\end{equation}
Within the power counting of section~\ref{sec:spectral}, the residue matrices are evaluated on the free mass shell and satisfy
\(R^\pm_{\bf k}\gamma^0R^\pm_{\bf k}=2E_{\bf k}R^\pm_{\bf k}\) and
\(R^+_{\bf k}\gamma^0R^-_{\bf k}=R^-_{\bf k}\gamma^0R^+_{\bf k}=0\). The
branch-diagonal data then evolve without mixing the two branches, also for split branches,
\begin{equation}\label{ghomdiag}
    \delta G_{{\bf k},\mu}^{H,{\rm diag}}(t_1,t_2)
    =\delta N_+{\cal B}_+\,e^{iE^+_{\bf k}y}e^{-\Gamma^+_{\bf k}(t_1+t_2)/2}
    +\delta N_-{\cal B}_-\,e^{-iE^-_{\bf k}y}e^{-\Gamma^-_{\bf k}(t_1+t_2)/2},
\end{equation}
so that the antifermion and fermion occupation shifts decay on the time scales \(1/\Gamma^+_{\bf k}\) and \(1/\Gamma^-_{\bf k}\), respectively, while
fermion--antifermion coherence enters only through
\(\delta G_{{\bf k},\mu,{\rm coh}}^{F}\).

\section{One-loop self-energy in the Yukawa model}
\label{app:selfenergy}
In this appendix we give the one-loop retarded self-energy of the model (\ref{yukawamodel}), from which the widths (\ref{yukawawidths}) and the dispersion shifts of figure~\ref{fig:branches} are obtained. As in section~\ref{sec:spectral}, we write
\begin{equation}
    \Sigma^R_{\bf k}(\omega)=A^\nu\gamma_\nu+C,\qquad A^\nu=a_{\bf k}K^\nu+b_{\bf k}u^\nu,\qquad C=c_{\bf k},
\end{equation}
with \(K=(\omega,\vec k)\). The vacuum part of \({\rm Re}\,\Sigma^R_{\bf k}\) is absorbed into the renormalized mass and field normalization of \(\Psi\) in an on-shell scheme at \(T=\mu=0\), so that \(E_{\bf k}=\sqrt{\vec k^2+M^2}\) is the vacuum pole; the vacuum part of the imaginary part is kept, since it contributes to the widths. For \(M>m_\chi+m_\phi\), the only one-loop cut that contains the quasiparticle poles is the two-particle cut \(\Psi\leftrightarrow\chi\phi\); the processes \(\Psi\phi\to\chi\) and \(\Psi\bar\chi\to\phi\) would require \(m_\chi>M+m_\phi\) and \(m_\phi>M+m_\chi\), respectively, and are kinematically forbidden.

\subsection{Imaginary part and decay widths}
\label{app:widths}
\paragraph{Imaginary part.}
The cut at positive frequency, \(\omega>0\), gives
\begin{equation}\label{imsigmacut}
    {\rm Im}\,A^\nu=-\frac{g^2}{2}\int d\Phi_2\,P^\nu\,F_-(E_\chi,E_\phi),
    \qquad
    {\rm Im}\,C=-\frac{g^2}{2}\,m_\chi\int d\Phi_2\,F_-(E_\chi,E_\phi),
\end{equation}
where \(P=(E_\chi,\vec p)\) and \(K-P=(E_\phi,\vec k-\vec p)\) are on shell, and the two-body phase space in the reservoir frame is
\begin{equation}\label{phasespace}
    \int d\Phi_2=\int\frac{d^3p}{(2\pi)^3\,2E_\chi\,2E_\phi}\,2\pi\,\delta(\omega-E_\chi-E_\phi).
\end{equation}
The statistical factor is the sum of the loss and gain terms,
\begin{align}\label{lossgain}
    F_-(E_\chi,E_\phi)&=\big[1-n_F(E_\chi-\mu)\big]\big[1+n_B(E_\phi)\big]+n_F(E_\chi-\mu)\,n_B(E_\phi)\nonumber\\
    &=1-n_F(E_\chi-\mu)+n_B(E_\phi),
\end{align}
corresponding to the decay \(\Psi\to\chi\phi\), with Pauli blocking of \(\chi\) and Bose enhancement of \(\phi\), and to the inverse process \(\chi\phi\to\Psi\). Since \(\chi\) carries the same charge as \(\Psi\), its occupation is \(n_F(E_\chi-\mu)\).

\paragraph{Width.}
Inserting Eq.~(\ref{imsigmacut}) into the definition of \(\Gamma_{\bf k}(\omega)\) in section~\ref{sec:spectral}, \(\Gamma_{\bf k}(\omega)=-(2/\omega)\,{\rm Im}\big[K_\nu A^\nu+MC\big]\), gives
\begin{equation}
    \Gamma_{\bf k}(\omega)=\frac{g^2}{\omega}\int d\Phi_2\,\big(K\cdot P+Mm_\chi\big)\,F_-(E_\chi,E_\phi).
\end{equation}
The combination \(2g^2(K\cdot P+Mm_\chi)\) is the spin-averaged squared matrix element of the decay. At the pole, \(K^2=M^2\) to the accuracy considered here, and the on-shell conditions \(P^2=m_\chi^2\) and \((K-P)^2=m_\phi^2\) give
\begin{equation}
    K\cdot P+Mm_\chi=\frac{1}{2}\Big[(M+m_\chi)^2-m_\phi^2\Big],
\end{equation}
which is independent of the integration variables.

\paragraph{Phase-space integral.}
In the reservoir frame we use \(d^3p=2\pi p^2dp\,d\cos\theta\), with \(\theta\) the angle between \(\vec p\) and \(\vec k\). Since \(E_\phi^2=\vec k^2+p^2-2|\vec k|p\cos\theta+m_\phi^2\), the angular integration of the delta function gives \(E_\phi/(|\vec k|p)\), and with \(p\,dp=E_\chi dE_\chi\),
\begin{equation}\label{phasespaceE}
    \int d\Phi_2\,f(E_\chi)=\frac{1}{8\pi|\vec k|}\int_{E_-}^{E_+}dE_\chi\,f(E_\chi).
\end{equation}
The integration limits follow from the condition \(|\cos\theta|\le1\). In the rest frame of the decaying particle, \(\chi\) has the energy and momentum
\begin{equation}
    E_*=\frac{M^2+m_\chi^2-m_\phi^2}{2M},\qquad
    p_*=\frac{\sqrt{\big[M^2-(m_\chi+m_\phi)^2\big]\big[M^2-(m_\chi-m_\phi)^2\big]}}{2M},
\end{equation}
and the boost to the reservoir frame gives \(E_\pm=(E_{\bf k}E_*\pm|\vec k|p_*)/M\). The energy of \(\chi\) is uniformly distributed between these limits, which reflects the isotropy of the decay in the rest frame. Evaluating at the fermion pole, \(\omega=E_{\bf k}\) to leading order, and using \(E_+-E_-=2|\vec k|p_*/M\), we obtain
\begin{equation}
    \Gamma^-_{\bf k}=\frac{M}{E_{\bf k}}\,\Gamma_0\,\frac{1}{E_+-E_-}\int_{E_-}^{E_+}dE\,F_-(E,E_{\bf k}-E),
    \qquad
    \Gamma_0=\frac{g^2p_*}{8\pi M^2}\Big[(M+m_\chi)^2-m_\phi^2\Big].
\end{equation}
In vacuum, \(F_-=1\), this reduces to the width \(\Gamma_0\) in the rest frame, multiplied by the time-dilation factor \(M/E_{\bf k}\).

\paragraph{Antifermion branch.}
At negative frequency, \(\omega=-E_{\bf k}\), the cut corresponds to the decay \(\bar\Psi\to\bar\chi\phi\) and its inverse. The same steps, with the antiparticle \(\bar\chi\) distributed with \(n_F(E_\chi+\mu)\), give the same expression with
\begin{equation}
    F_+(E_\chi,E_\phi)=1-n_F(E_\chi+\mu)+n_B(E_\phi).
\end{equation}
Since \(F_+\) is obtained from \(F_-\) by \(\mu\to-\mu\), the widths satisfy \(\Gamma^+_{\bf k}(\mu)=\Gamma^-_{\bf k}(-\mu)\), in agreement with Eq.~(\ref{Csymbranches}).

\paragraph{Closed form.}
The energy integrals are elementary,
\begin{align}\label{widthsclosed}
    \Gamma^\mp_{\bf k}=\frac{M}{E_{\bf k}}\,\Gamma_0\Bigg\{1+\frac{T}{E_+-E_-}\Bigg[&
    \ln\frac{1+e^{-(E_+\mp\mu)/T}}{1+e^{-(E_-\mp\mu)/T}}
    +\ln\frac{1-e^{-(E_{\bf k}-E_-)/T}}{1-e^{-(E_{\bf k}-E_+)/T}}\Bigg]\Bigg\},
\end{align}
where the first logarithm describes the Pauli blocking by the charged reservoir fermion and the second the Bose enhancement by the scalar. For \(\mu>0\), the excess of \(\chi\) particles over antiparticles blocks the fermion decay more strongly than the antifermion decay, so that \(\Gamma^-_{\bf k}<\Gamma^+_{\bf k}\), as shown in figure~\ref{fig:branches}. For the parameters used there, \(E_-=0.241M\), \(E_+=1.103M\), \(p_*=0.431M\) and \(\Gamma_0=2.08\times10^{-3}M\).

\subsection{Real part and dispersion relations}
\label{app:dispersion}
With the renormalization prescription stated above, the shifts \(\Omega^\pm_{\bf k}-E_{\bf k}\) are given by the thermal part of \({\rm Re}\,\Sigma^R_{\bf k}\), which depends on \(T\) and \(\mu\) and is ultraviolet finite.

\paragraph{Thermal part of the self-energy.}
In the real-time formalism, the thermal part of the one-loop self-energy is obtained by replacing, in turn, the \(\phi\) and the \(\chi\) propagator by its on-shell thermal part, \(-2\pi i\,n_B\,\delta(Q^2-m_\phi^2)\) and \(+2\pi i\,n_F\,\delta(P^2-m_\chi^2)(\slashed P+m_\chi)\), respectively, while the other propagator is taken as a principal value. This gives
\begin{align}\label{resigmathermal}
    {\rm Re}\,\Sigma^{R,T}_{\bf k}(\omega)
    =\;&g^2\int\frac{d^3q}{(2\pi)^3}\sum_{s=\pm}\frac{n_B(E_\phi)}{2E_\phi}\,
    \mathcal P\frac{\slashed P_s+m_\chi}{P_s^2-m_\chi^2}\Bigg|_{P_s=K-Q_s}\nonumber\\
    &-g^2\int\frac{d^3p}{(2\pi)^3}\sum_{s=\pm}\frac{n_F(E_\chi-s\mu)}{2E_\chi}\,
    \mathcal P\frac{\slashed P_s+m_\chi}{(K-P_s)^2-m_\phi^2},
\end{align}
with \(Q_s=(sE_\phi,\vec q)\), \(E_\phi=\sqrt{\vec q^{\,2}+m_\phi^2}\), and, in the second term, \(P_s=(sE_\chi,\vec p)\), \(E_\chi=\sqrt{\vec p^{\,2}+m_\chi^2}\). The index \(s=+\) (\(s=-\)) of the fermionic term corresponds to \(\chi\) particles (antiparticles), with occupation \(n_F(E_\chi\mp\mu)\); this is the only source of an odd dependence on \(\mu\).

\paragraph{Angular integrals.}
With \(\cos\theta\) the angle between the loop momentum and \(\vec k\), the denominators are linear in \(\cos\theta\),
\begin{align}
    P_s^2-m_\chi^2&=D^\phi_s+2|\vec k|q\cos\theta,\qquad D^\phi_s=K^2+m_\phi^2-m_\chi^2-2s\omega E_\phi,\\
    (K-P_s)^2-m_\phi^2&=D^\chi_s+2|\vec k|p\cos\theta,\qquad D^\chi_s=K^2+m_\chi^2-m_\phi^2-2s\omega E_\chi .
\end{align}
The angular integrals are elementary principal values,
\begin{align}
    I_0(D,B)&=\mathcal P\!\int_{-1}^{1}\frac{dx}{D+Bx}=\frac{1}{B}\ln\left|\frac{D+B}{D-B}\right|,\nonumber\\
    I_1(D,B)&=\mathcal P\!\int_{-1}^{1}\frac{x\,dx}{D+Bx}=\frac{2-D\,I_0(D,B)}{B}.
\end{align}
The components of \(A^\nu\) along \(u^\nu\) and along \(\hat{\bf k}\), and the scalar part, then read
\begin{align}
    A^0&=\frac{g^2}{4\pi^2}\sum_{s=\pm}\Bigg[\int_0^\infty\!\frac{q^2dq}{2E_\phi}\,n_B(E_\phi)\,(\omega-sE_\phi)\,I_0^\phi\nonumber\\
    &\hspace{5.5em}-\int_0^\infty\!\frac{p^2dp}{2E_\chi}\,n_F(E_\chi-s\mu)\,sE_\chi\,I_0^\chi\Bigg],\nonumber\\
    A^{\hat{\bf k}}&=\frac{g^2}{4\pi^2}\sum_{s=\pm}\Bigg[\int_0^\infty\!\frac{q^2dq}{2E_\phi}\,n_B(E_\phi)\,\big(|\vec k|I_0^\phi-qI_1^\phi\big)\nonumber\\
    &\hspace{5.5em}-\int_0^\infty\!\frac{p^2dp}{2E_\chi}\,n_F(E_\chi-s\mu)\,p\,I_1^\chi\Bigg],\\
    C&=\frac{g^2m_\chi}{4\pi^2}\sum_{s=\pm}\Bigg[\int_0^\infty\!\frac{q^2dq}{2E_\phi}\,n_B(E_\phi)\,I_0^\phi
    -\int_0^\infty\!\frac{p^2dp}{2E_\chi}\,n_F(E_\chi-s\mu)\,I_0^\chi\Bigg],\nonumber
\end{align}
where \(I_{0,1}^\phi=I_{0,1}(D^\phi_s,2|\vec k|q)\) and \(I_{0,1}^\chi=I_{0,1}(D^\chi_s,2|\vec k|p)\). The remaining radial integrals have integrable logarithmic singularities at the points where \(|D|=B\), and are evaluated by adaptive quadrature.

\paragraph{Projection and dispersion shifts.}
Comparing \(A^\nu\gamma_\nu\) with \(a_{\bf k}\slashed k+b_{\bf k}\slashed u\) gives
\begin{equation}
    a_{\bf k}=\frac{A^{\hat{\bf k}}}{|\vec k|},\qquad b_{\bf k}=A^0-a_{\bf k}\,\omega,\qquad c_{\bf k}=C,
\end{equation}
and the definition of \(\Omega_{\bf k}(\omega)\) in section~\ref{sec:spectral}, evaluated on the free mass shell as in Eq.~(\ref{branchdefexplicit}), gives
\begin{equation}
    \Omega^\mp_{\bf k}=E_{\bf k}+\frac{1}{E_{\bf k}}\Big[a_{\bf k}M^2+b_{\bf k}\,\omega+c_{\bf k}M\Big]_{\omega=\pm E_{\bf k}}.
\end{equation}

\subsection{Checks}
\label{app:checks}
We have checked the numerical evaluation of both parts of the self-energy as follows. (i) For massless particles on the light cone, \(\omega=|\vec k|\), Eq.~(\ref{resigmathermal}) gives \(\Omega_{\bf k}^2-\vec k^2=m_\infty^2\) independently of \(|\vec k|\), with the scalar contribution \(g^2T^2/12\) and the fermion contribution \(g^2(T^2/24+\mu^2/8\pi^2)\), which add up to the asymptotic thermal mass \(m_\infty^2=g^2(T^2+\mu^2/\pi^2)/8\); with small regulator masses \(m_\chi=m_\phi=10^{-3}T\), our numerical evaluation reproduces these values to within \(0.1\%\). (ii) For the massive case of figure~\ref{fig:branches}, both the widths and the dispersion relations satisfy \(\Gamma^\pm_{\bf k}(\mu)=\Gamma^\mp_{\bf k}(-\mu)\) and \(\Omega^\pm_{\bf k}(\mu)=\Omega^\mp_{\bf k}(-\mu)\), Eq.~(\ref{Csymbranches}), to machine precision, as required by charge conjugation. (iii) The widths obtained by inserting the numerically evaluated imaginary parts of \(A^\nu\) and \(C\) into the definition of \(\Gamma_{\bf k}(\omega)\) agree with the closed form (\ref{widthsclosed}) to machine precision, for both branches and both signs of \(\mu\). The scripts used for all numerical results in section~\ref{sec:example} and appendix~\ref{app:accuracy} are available from the authors.

\section{Numerical test of the analytical solution}
\label{app:accuracy}
To test the approximations of section~\ref{sec:statistical}, we compare the analytical solution (\ref{gIt1t2}) with a frequency-resolved evaluation of Eq.~(\ref{gIpolepairs}), which uses the frequency dependence of \(\Sigma^F_{{\bf k},\mu}(\omega)\) obtained from the decay cut of the model (appendix~\ref{app:widths}) and includes the cross terms. Since the spectral propagator in Eq.~(\ref{gIpolepairs}) has the pole form, the integral is not meant to be extended to frequencies far from the resonances, where the amplitudes receive corrections of relative order \(g^2\) beyond the present accuracy. We therefore split the reference result as follows. For each diagonal term, the integral with \(\Sigma^F_{{\bf k},\mu}\) frozen at the pole is performed analytically over the entire real axis, so that the Lorentzian tails are included exactly. The effect of the frequency dependence of \(\Sigma^F_{{\bf k},\mu}\), i.e.\ the difference between the integrals with the actual and the frozen self-energy, and the cross terms are evaluated numerically in windows of half-width \(W\) around the two poles. As a measure of the deviation we use the Frobenius norm of the \(4\times4\) matrices, \(\|G^I_{\rm ref}-G^I\|/\|G^I\|\). Since the reference calculation also uses the pole form of the spectral propagator, it tests the approximations made in the statistical propagator, namely the evaluation of \(\Sigma^F_{{\bf k},\mu}\) at the poles and the omission of the cross terms, but not the quasiparticle form of the spectral function itself. A direct numerical solution of the Kadanoff--Baym equations with the model self-energy would provide such a test.

\begin{figure}[htbp]
\centering
\includegraphics[width=0.7\textwidth]{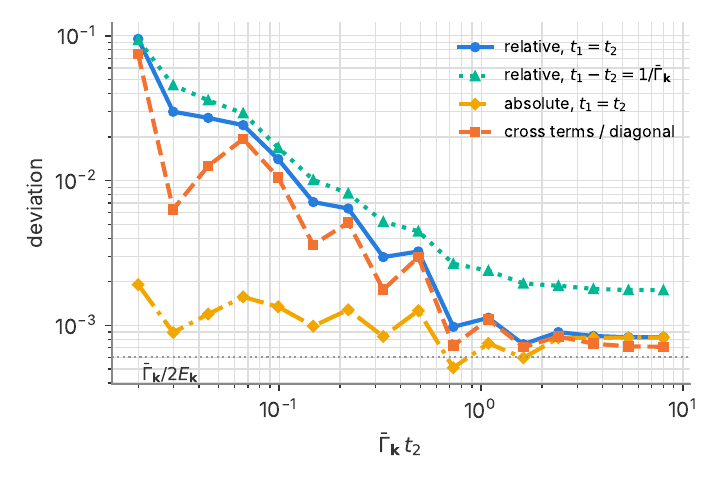}
\caption{Deviation between the frequency-resolved evaluation of Eq.~(\ref{gIpolepairs}) and the analytical solution (\ref{gIt1t2}), as a function of \(t_2\): relative deviation at equal times (circles) and at \(t_1-t_2=1/\bar\Gamma_{\bf k}\) (triangles), absolute deviation at equal times normalized to the equilibrium value (diamonds), and relative size of the cross terms (squares). Frobenius norms of the \(4\times4\) matrices are used; \(\mu=0.6\,T\), \(W=0.45M\), and the other parameters are those of figure~\ref{fig:branches}. The dotted line marks \(\bar\Gamma_{\bf k}/(2E_{\bf k})\).}
\label{fig:accuracy}
\end{figure}

The result is converged with respect to both the windows and the numerical resolution. At \(\bar\Gamma_{\bf k}t_2=5\) and equal times, the relative deviation is \(9.0\times10^{-4}\), \(8.2\times10^{-4}\) and \(8.1\times10^{-4}\) for \(W=0.3M\), \(0.45M\) and \(0.6M\), and it is unchanged when the frequency grid is refined by a factor of three. At unequal times, \(t_1-t_2=1/\bar\Gamma_{\bf k}\), the deviation is \(1.75\times10^{-3}\) for all three windows. Figure~\ref{fig:accuracy} shows the time dependence for \(W=0.45M\) and \(\mu=0.6\,T\). On the relaxation time scale, \(\bar\Gamma_{\bf k}t_2\gtrsim1\), the relative deviation is \(0.8\times10^{-3}\) at equal times and \(1.8\times10^{-3}\) at unequal times, and the cross terms amount to \(7\times10^{-4}\) of the diagonal terms; all are of the order of the estimate \(\bar\Gamma_{\bf k}/(2E_{\bf k})=5.9\times10^{-4}\). The late-time correlator is thus consistent with the KMS relation to the retained on-shell accuracy; since it is tested at a few time arguments, this comparison does not by itself establish the frequency-dependent KMS relation. At early times, \(\bar\Gamma_{\bf k}t_2\lesssim0.1\), the relative deviation grows to several percent. This is a large relative error in a small quantity: normalized to the equilibrium value \(\|G^I(\infty)\|\), the absolute deviation stays below \(2\times10^{-3}\) at all times.

\acknowledgments

A. C. acknowledges financial support from the Universidad Técnica Federico Santa María  through the Internal Master's Scholarship, Grant No. 003/2026.

\bibliographystyle{JHEP}
\bibliography{references}

\end{document}